\documentclass{aa}  

\usepackage{bbm}
\usepackage{graphicx}
\usepackage[varg]{txfonts}
\usepackage[colorlinks=true, linkcolor=blue, urlcolor=blue, citecolor=blue]{hyperref}
\usepackage[capitalize]{cleveref}
\usepackage{xcolor}

\renewcommand{\eprint}[2][]{%
  \if!#1!%
    \href{https://arxiv.org/abs/#2}{\texttt{#2}}%
  \else
    \href{https://arxiv.org/abs/#2}{\texttt{#1\arxivprefixesep\ignorespaces#2}}%
  \fi}

\crefname{section}{Sect.}{Sects.}
\Crefname{section}{Section}{Sections}

\crefname{figure}{Fig.}{Figs.}
\Crefname{figure}{Figure}{Figures}

\crefname{equation}{Eq.}{Eqs.}
\Crefname{equation}{Equation}{Equations}

\begin{document}

\title{Spatio-spectral Bayesian radio interferometric imaging of ESO137-006 and -007}

\author{
   Richard Fuchs \inst{1} 
   \and
   Jakob Knollmüller \inst{2,3}
   \and 
   Jakob Roth \inst{4}
   \and 
   Vincent Eberle \inst{3,5}
   \and
   Philipp Frank \inst{3,6}
   \and
   Philipp Arras \inst{3}
   \and
   Torsten A. Enßlin \inst{3,5,7}
   \and 
   Lukas Heinrich \inst{1}
}

\institute{
   Technical University of Munich, TUM School of Natural Sciences, Boltzmannstr. 2, 85748 Garching, Germany \\
   \email{richard.fuchs@tum.de}
   \and
   Technische Universität München (TUM), Boltzmannstr. 3, 85748 Garching, Germany
   \and
   Max Planck Institute for Astrophysics, Karl-Schwarzschild-Str. 1, 85748 Garching, Germany
   \and
   Max Planck Computing and Data Facility, Gießenbachstraße 2, 85748 Garching
   \and
   Faculty of Physics, Ludwig-Maximilians-Universität (LMU), Geschwister-Scholl-Platz 1, 80539 Munich, Germany
   \and
   Kavli Institute for Particle Astrophysics \& Cosmology (KIPAC), Stanford University, CA 94305, Stanford, USA
   \and
   German Center for Astrophysics, Postplatz 1, 02826 Görlitz, Germany
}

\date{Received XXXX; accepted XXXX}

\abstract{
State-of-the-art radio interferometers observe wide fields of view over many frequency channels that allow us to produce sky maps of high sensitivity from increasingly large datasets. The observations contain various radio sources that show different spatial and spectral behavior. To make full use of such data, it is necessary to build sky models that separate the astrophysical components and describe their frequency behavior. We present a multi-frequency extension of the Bayesian imaging algorithm \texttt{resolve} with explicit spectral modeling of the radio sky, which remains tractable for large datasets. The method uses a multi-component prior to describe point sources, extended sources, and diffuse background emission, and incorporates the expected spectral behavior of the individual radio sources into a generative description of the sky. We demonstrate the applicability of the framework on a wide-field MeerKAT observation of the radio galaxies ESO137-006 and ESO137-007, where it separates the different components and recovers their sky brightness, spectral index, and spectral curvature, together with the remaining uncertainties. On synthetic data resembling this observation, the method reliably recovers the spectral index and curvature of both radio galaxies in their bright parts and the spectral index of the brighter compact sources. Since the spectral behavior is constrained jointly by all frequency channels, our spectral index maps do not inherit the independent errors of separately reconstructed sub-band images. Using the posterior samples of the spectral index and curvature maps, we perform a spectral analysis of both galaxies. Along the tail of the head-tail galaxy ESO137-007, the spectral index steepens with increasing distance from the head, while the spectral curvature becomes increasingly negative where it is well constrained, consistent with radiative aging of the relativistic electrons. The most prominent collimated synchrotron thread of ESO137-006 shows a steep spectrum, in agreement with previous studies, and no significant curvature.
}


\maketitle
\nolinenumbers

\section{Introduction} \label{sec:introduction}

A new generation of radio interferometers, such as MeerKAT, the Australian Square Kilometre Array Pathfinder (ASKAP), and the upcoming Square Kilometre Array (SKA), is advancing the field of radio interferometric imaging. These arrays observe the sky over wide fields of view (FOVs) of up to several degrees and across many frequency channels, producing increasingly large and sensitive datasets. Their observations often contain superpositions of multiple astrophysical components at varying spatial scales, which show different morphological and spectral behaviors. The latter is particularly important, as it reveals the underlying physical processes. For synchrotron emission, the spectral index encodes the energy distribution of the relativistic electrons, and since radiative losses deplete the most energetic electrons first, an aging population develops a curved, increasingly steep spectrum \citep{kardashev1962, pacholczyk1970, jaffe1973}. Together with the spectral index, the spectral curvature thus traces the age of the emitting electrons.

Recovering these spectral properties, however, first requires reconstructing the sky brightness from the interferometric data. This is an ill-posed inverse problem, since the measured data are noisy and incomplete Fourier components of the sky and many different sky images remain consistent with the same data \citep{smirnov2011}. A physically meaningful reconstruction therefore requires regularization or prior knowledge about the observed sky. For multi-frequency data, this knowledge can include the expected spectral behavior of the sources, such that a joint reconstruction of all channels combines their information and recovers the spectral properties as part of the reconstruction itself.

Over the past decades, a variety of imaging techniques have been developed to address this problem. The classical \texttt{CLEAN} algorithm \citep{hogbom1974} and its variants \citep{schwab1983, cornwell2008, offringa2017} describe the sky as a collection of point sources, which they iteratively identify and subtract from the data. They typically reconstruct each frequency channel independently and derive the spectral properties only in a post-processing step, which can be noisy and inaccurate, especially in the presence of imaging artifacts. Moreover, extended emission remains difficult to reconstruct, the methods often need to be steered manually, and they yield no uncertainty estimates (see, for example, \citealt{arras2021}). Wideband variants such as multi-scale multi-frequency synthesis model the spectrum of each sky component as a low-order polynomial in the logarithm of the frequency, which yields spectral index and curvature maps jointly with the image. However, these maps become unreliable in faint regions, where they are usually masked \citep{rau2011}.

Another family of imaging techniques is based on compressed sensing, which was first applied to radio interferometry by \citet{wiaux2009}. These methods formulate imaging as a convex optimization problem regularized by sparsity priors, for example in several wavelet bases as in \texttt{SARA} \citep{carrillo2012}. They reconstruct compact and extended emission with a higher fidelity and resolution than \texttt{CLEAN} \citep{dabbech2018} and have been extended to wideband imaging \citep{abdulaziz2019} and uncertainty quantification \citep{liaudat2024}. Learned plug-and-play regularizers \citep{terris2025} have recently also been combined with an explicit spectral model \citep{tang2026}.

Other approaches are based on Bayesian inference, which provides uncertainty quantification through the posterior distribution of the sky. Many Bayesian algorithms explore this posterior by sampling \citep{cai2018, tiede2022}, including the hierarchical framework of \citet{tiede2026} and its multi-frequency extension \texttt{CHIBI} \citep{chavez2026}, which jointly reconstructs the sky and its spectrum. Sampling characterizes the posterior in detail but remains computationally demanding for large observations \citep{cai2018}.

A more efficient alternative is to approximate the posterior distribution with variational inference, as done by the Bayesian imaging algorithm \texttt{resolve}\footnote{\url{https://gitlab.mpcdf.mpg.de/ift/resolve}} \citep{junklewitz2016, arras2019}, which we use in this work. It has been applied to various radio interferometric datasets \citep{arras2022, kim2024, kim2025a} and extended to direction-dependent calibration \citep{roth2023} and polarization imaging \citep{arras2025, kim2025b}. Compared to \texttt{CLEAN}, it achieves a higher image fidelity, super-resolution, and uncertainty quantification, albeit at a higher computational cost \citep{arras2021}. The \texttt{fast-resolve} algorithm \citep{roth2024} reduced this cost and enabled Bayesian reconstructions of MeerKAT wide-field observations. Recently, \texttt{aim-resolve} \citep{fuchs2026} combined Bayesian imaging with deep-learning-based source detection to automatically reconstruct and separate different sources with a multi-component model.

Internally, \texttt{resolve} builds on information field theory \citep{ensslin2019} and its implementation in the \texttt{NIFTy}\footnote{\url{https://github.com/NIFTy-PPL/NIFTy}} Python package \citep{selig2013, nifty5, edenhofer2024}, which provides flexible generative models and efficient variational inference algorithms \citep{knollmueller2020, frank2021}. In X-ray and $\gamma$-ray imaging, such generative models with an explicit spectral description have already led to improved reconstructions and more reliable spectral properties \citep{scheel2023, westerkamp2024, guardiani2025, eberle2026}.

In this work, we apply such multi-frequency models to radio interferometric data. For this purpose, we extend the multi-component approach of \texttt{aim-resolve} \citep{fuchs2026} to multiple frequencies with explicit spectral models for each component. In contrast to an early multi-frequency extension of \texttt{resolve} by \citet{junklewitz2015}, which described the sky as a single field with limited spatial resolution, our multi-component model separates the individual astrophysical sources and assigns each its own spectral model. We further extend the \texttt{fast-resolve} algorithm to the multi-frequency setting, which keeps the inference efficient and allows us to reach high spatial resolutions even for large datasets.

We apply this framework to an L-band (856--1712\,MHz) MeerKAT \citep{jonas2016} observation of the wide-angle tail radio galaxy ESO137-006 in the Norma cluster \citep{woudt2008}. The field contains a wealth of diverse sources, including the head-tail galaxy ESO137-007, as well as the first collimated synchrotron threads discovered between the two lobes of a radio galaxy, which \citet{ramatsoku2020} found in the first \texttt{CLEAN} reconstruction of these data. Since then, the dataset has been revisited by several imaging studies \citep{dabbech2022, roth2024, bester2024}, of which \citet{dabbech2022} also derived spectral index maps with a compressed-sensing approach. Since our model describes the frequency dependence explicitly, we focus on the recovered spectral behavior of the galaxies.

The paper is structured as follows. In \cref{sec:methods}, we set up the generative model and the inference scheme. In \cref{sec:applications}, we first validate the method on synthetic data and then apply it to the MeerKAT observation, comparing our spectral index maps to those of \citet{dabbech2022}. Finally, we use the posterior samples of the spectral index and curvature for a spectral analysis of the radio galaxies ESO137-006 and ESO137-007.

\section{Methods} \label{sec:methods}

This section describes the generative model and inference scheme used to reconstruct multi-frequency radio interferometric data. We view the problem from a Bayesian perspective, in which the posterior probability $P(I|d)$ is defined by the likelihood $P(d|I)$, the prior $P(I)$, and the evidence $P(d)$ according to Bayes' theorem
\begin{equation} \label{eq:bayes}
   P(I|d) = \frac{P(d|I) P(I)}{P(d)},
\end{equation}
where $I$ represents the sky brightness distribution and $d$ the observed data.

\subsection{Prior model} \label{sec:prior-model}

The observed radio sky contains emission of different physical origins, which can be expected to have different morphological and statistical properties. In addition to the spatial modeling of the sky brightness distribution, we explicitly incorporate the spectral behavior and the primary beam into the generative model.

\subsubsection{Multi-component sky description} \label{sec:mc-sky}

For the spatial modeling of the sky, we follow the multi-component approach of \citet{fuchs2026}, which allows a flexible sky description consisting of different prior models for extended sources $I^{\text{e}}_{i}$, point sources $I^{\text{p}}_{j}$, and a diffuse background component $I^{\text{b}}$,
\begin{equation} \label{eq:mc-model}
   I = I^{\text{b}} + \sum_i^N I^{\text{e}}_{i} + \sum_j^M I^{\text{p}}_{j}.
\end{equation}
The background field and the extended sources are described by Gaussian processes (GPs) with individual, learnable correlation structures \citep{arras2022}, whereas each point source follows an independent log-normal prior. To give the extended sources compact support, their GP is multiplied by a Gaussian taper with a fixed covariance, such that the brightness smoothly vanishes toward the boundaries of the respective sub-grid.

\subsubsection{Multi-frequency prior model} \label{sec:mf-prior}

We extend this multi-component sky description to multiple frequencies by parameterizing the frequency behavior of each component. The radio emission of galaxies is typically dominated by synchrotron radiation, whose frequency spectrum can be described by a power law, or a superposition of power laws. Each power law is inherited from the energy distribution of a shock-accelerated electron population and is characterized by its spectral index $\alpha$. Since observed spectra rarely follow a pure power law over a wide frequency range, they are commonly described by a second-order expansion of the logarithmic sky brightness around a reference frequency $\bar{\nu}$,
\begin{equation} \label{eq:curvature}
   \ln I(\nu) \approx \ln I(\bar{\nu}) + \alpha \ln\frac{\nu}{\bar{\nu}} + \beta \ln^2\frac{\nu}{\bar{\nu}},
\end{equation}
where the spectral curvature $\beta$ describes how the spectral index changes with frequency. A negative curvature corresponds to a spectrum that steepens toward higher frequencies, as expected for an aging electron population. Beyond this smooth curvature, real spectra can also show sharper features, such as spectral breaks and low-frequency turnovers \citep{ensslin2001, condon2016}.

Consequently, we model the frequency dependence as a curved power law with smooth, spatially varying spectral index and curvature, and collect all remaining spectral structure in a deviation term. For the background component, the model reads
\begin{equation} \label{eq:mf-model}
   I^{\text{b}}(x, \nu) = I^{\text{b}}(x, \bar{\nu}) \exp\!\Big[ \alpha^{\text{b}}(x)\, y + \beta^{\text{b}}(x)\, q(y) + \delta^{\text{b}}(x, \nu) \Big],
\end{equation}
with $y = \ln(\nu/\bar{\nu})$ and the curvature basis
\begin{equation} \label{eq:q-basis}
   q(y) = y^2 - k\,y, \qquad k = \frac{\sum_i y_i^3}{\sum_i y_i^2},
\end{equation}
where the sums run over the model frequencies $\nu_i$.
Here, $I^{\text{b}}(x, \bar{\nu})$ is the sky brightness at the reference frequency, $\alpha^{\text{b}}(x)$ the spectral index map, $\beta^{\text{b}}(x)$ the spectral curvature map, and $\delta^{\text{b}}(x, \nu)$ the deviation term with $\delta^{\text{b}}(x, \bar{\nu}) = 0$. The basis $q$ is $y^2$ orthogonalized against $y$ over the model frequencies, and the deviation term is orthogonal to both $y$ and $q(y)$. The explicit definitions are given in \cref{app:spectral-basis}. Hence, $\beta$ is the coefficient of $y^2$ and thus identical to the curvature of \cref{eq:curvature}, while $\alpha$ is the least-squares slope of the logarithmic spectrum through the reference point. For a curved power law, this equals the local spectral index at $\bar{\nu}\,e^{k/2}$, which is close to the logarithmic center of the band, and it is related to the spectral index at the reference frequency of \cref{eq:curvature} by $\alpha(\bar{\nu}) = \alpha - k\beta$. This choice largely decorrelates the spectral index and curvature, such that $\alpha$ describes the well-constrained mean slope over the band and does not absorb the larger uncertainty of $\beta$. It also makes $\alpha$ directly comparable to spectral indices computed from two sub-band images (\cref{sec:comparison}). In this description, $\alpha$ and $\beta$ keep their physical meaning, while $\delta$ flexibly absorbs any remaining spectral features. A similar model without the curvature term has already been used for multi-frequency reconstructions in X-ray and $\gamma$-ray imaging \citep{scheel2023, westerkamp2024, guardiani2025, eberle2026}, while a model without the curvature and deviation terms was used in the early multi-frequency extension of \texttt{resolve} \citep{junklewitz2015}.

The fields $I^{\text{b}}(x, \bar{\nu})$, $\alpha^{\text{b}}(x)$, and $\beta^{\text{b}}(x)$ are modeled with two-dimensional GPs, where the spectral index and curvature share a common power spectrum. The deviation term $\delta^{\text{b}}(x, \nu)$ is described by a Wiener process in the frequency direction, which starts at the reference frequency and is spatially correlated with the same power spectrum as the spectral index and curvature. Any mean slope or curvature of this process over the frequency band would be degenerate with $\alpha$ and $\beta$. We therefore remove its projections onto $y$ and $q(y)$ over the model frequencies, as detailed in \cref{app:spectral-basis}, such that $\delta$ only captures spectral structure beyond the curved power law.

For the extended sources, we employ the same spectral model as for the background, but multiply each frequency channel of the three-dimensional sky by the two-dimensional Gaussian taper, analogous to \cref{sec:mc-sky}. We note that the background field and all extended sources have separate spatial and spectral parameters. The point sources are modeled by individual spectral models for each source, with a log-normal prior for the reference-frequency sky brightness, normal priors for the spectral index and curvature, and a Wiener process in the frequency direction.

\subsubsection{Primary beam correction} \label{sec:primary-beam}

Our prior model describes the intrinsic sky brightness $I(x, \nu)$, as an instrument with equal sensitivity in all directions would observe it. Real antennas, however, are most sensitive in their pointing direction, which is described by the primary beam $B(x, \nu)$. The beam is the power pattern of a single antenna that equals one at the pointing center and falls off toward the edges of the field. For identical antennas and a beam that is constant during the observation, the interferometer observes the apparent sky
\begin{equation} \label{eq:apparent-sky}
   I^{\text{app}}(x, \nu) = B(x, \nu)\, I(x, \nu).
\end{equation}
While sources near the pointing center appear almost unchanged, distant sources can be strongly attenuated. This is particularly important for multi-frequency imaging, because the beam width is set by diffraction at the antenna aperture and scales approximately as $\nu^{-1}$. Away from the pointing center, the attenuation therefore increases with frequency, which steepens the apparent spectra and introduces an artificial spectral curvature. By including the beam in the forward model, we reconstruct the intrinsic sky directly, such that its spectral index and curvature are free of these beam-induced distortions, up to the accuracy of the beam model.

In total, the multi-frequency and multi-component (M\&M) prior model allows a flexible description of the intrinsic radio sky at several frequencies and across different spatial scales.

\subsection{Measurement equation and likelihood} \label{sec:likelihood}

In radio interferometry, we measure the electric fields of several radio telescopes and correlate them to obtain the so-called visibilities, which are Fourier components of the sky brightness distribution. The relation between sky brightness $I$ and the visibilities $V$ is defined by the radio interferometric measurement equation (RIME), which for an unpolarized interferometer with identical antennas is given by (see, for example, \citealt{smirnov2011})
\begin{equation} \label{eq:rime}
   V(u,v,w,\nu) = \int \frac{I^{\text{app}}(l,m,\nu)}{n(l,m)} e^{-2\pi i [ul + vm + w(n(l,m) -1)]} dl \, dm,
\end{equation}
where ($l$, $m$, $n(l,m) = \sqrt{1 - l^2 - m^2}$) are the sky coordinates, $\nu$ is the observing frequency, and ($u$, $v$, $w$) the relative positions of antenna pairs.

In practice, the measured visibilities are corrupted by noise and only available at sparse locations in Fourier space. We therefore model the measurement process as a linear operation $R$ on the sky brightness distribution with an additive noise term,
\begin{equation} \label{eq:me}
   V = R\,I + n.
\end{equation}
Similar to \citet{arras2021}, we assume Gaussian noise statistics with diagonal covariance $N$, $n \sim \mathcal{G}(n,N)$, yielding a Gaussian likelihood, whose negative logarithm takes the form
\begin{equation} \label{eq:ham}
   H(V|I) = \frac{1}{2} (V - R\,I)^\dagger N^{-1} (V - R\,I) + \text{const},
\end{equation}
with $\dagger$ denoting the complex conjugate transpose. Here, $R$ is the response function defined in \cref{eq:rime}, which maps the sky brightness distribution $I$ to the visibility space. 

In the classical \texttt{resolve} framework, the likelihood has to be evaluated at every update step of the inference, which requires repeated computation of $R\,I$. For datasets with hundreds of millions of visibilities and many frequency channels, this becomes computationally very expensive. \Citet{roth2024} introduced the \texttt{fast-resolve} algorithm to address this issue, which transforms \cref{eq:me} into image space by multiplying both sides by $R^\dagger N^{-1}$, yielding
\begin{align}
   R^\dagger N^{-1} V &= R^\dagger N^{-1} R\,I + R^\dagger N^{-1} n \nonumber \\
   I^{\text{D}} &= R'I + n'. \label{eq:fast-rime}
\end{align}
Here $I^{\text{D}} = R^\dagger N^{-1} V$ denotes the naturally weighted dirty image, $R' = R^\dagger N^{-1} R$ is the new response function, and $n' = R^\dagger N^{-1} n$ the resulting noise term with covariance $N' = R^\dagger N^{-1} R$, all defined in image space. With $R^{\dagger} N^{-1}$ being a linear transformation, the noise term $n'$ remains Gaussian and the corresponding negative log-likelihood reads
\begin{equation} \label{eq:fast-ham}
   H(I^{\text{D}}|I) = \frac{1}{2} (I^{\text{D}} - R'I)^\dagger N'^{-1} (I^{\text{D}} - R'I) + \text{const}.
\end{equation}
The computational speedup of \texttt{fast-resolve} comes from approximating the new response function $R'$ as a convolution with the interferometer's point spread function (PSF) $I^\text{PSF}$, using fast Fourier transforms (FFTs),
\begin{equation}
   R'I \approx P^\dagger\, \text{FFT}^{-1} \left[ \text{FFT}(I^\text{PSF}) \cdot \text{FFT}(P\,I) \right],
\end{equation}
and the application of $N'^{-1}$ by another convolution with an appropriate inverse noise kernel $K^{-1}$, applied to an image $f$,
\begin{equation}
   N'^{-1} f \approx \text{FFT}^{-1} \left[ K^{-1} \cdot \text{FFT}(f) \right].
\end{equation}
Since the convolution kernels $I^\text{PSF}$ and $K^{-1}$ can be precomputed, both convolutions can be implemented efficiently, which significantly reduces the computational cost of evaluating the likelihood during inference. For more details on the implementations of the kernels, we refer to \citet{roth2024}.

\subsection{Posterior inference} \label{sec:inference}

Given the M\&M prior model and the \texttt{fast-resolve} likelihood, we want to estimate the posterior distribution in \cref{eq:bayes}. In order to apply the \texttt{fast-resolve} algorithm to multi-frequency data, we need to extend the kernels and the inference scheme to the multi-frequency setting.

\subsubsection{Spectral extension of \texttt{fast-resolve}} \label{sec:mf-fast-inference}

To account for the approximations of \cref{sec:likelihood}, \texttt{fast-resolve} uses a major--minor cycle inference scheme, in which the minor cycles optimize the current posterior estimate of the sky brightness using variational inference (see \cref{sec:nifty-inference}) and the major cycles correct for approximation errors by applying the exact response function. Starting from $I_{0} = 0$, such that the first residual is the dirty image itself, the $i$-th major cycle computes the residual
\begin{equation} \label{eq:major}
   d_i = I^{\text{D}} - R^\dagger N^{-1} R\,I_{i-1},
\end{equation}
where $I_{i-1}$ is the posterior mean of the preceding minor cycle. The subsequent minor cycle then refines this estimate by approximating the posterior of $I$ for the measurement equation
\begin{equation} \label{eq:minor}
   d_i = I^{\text{PSF}} \ast (I - I_{i-1}) + n',
\end{equation}
which only involves the fast convolutions. The cycles are repeated until no significant structures remain in the residual and the posterior estimate no longer changes.

We now extend this scheme to generative models with multiple frequency channels. In practice, the observed data can have hundreds of frequency channels, making it computationally infeasible to define a model with the same number of channels at a sufficient resolution. Instead, we define a model with fewer channels and let each model channel represent a frequency range of the data. The response function $R$ then maps the sky brightness distribution with $c_m$ model frequency channels to the visibility space with $c_d$ data channels, where $c_m \ll c_d$. 

Accordingly, we generate a dirty image $I^{\text{D}}$ with two spatial dimensions and $c_m$ frequency channels by applying $R^\dagger N^{-1}$ to the observed visibilities. Similarly, we adapt the convolution kernels for the response function $I^\text{PSF}$ and the inverse noise covariance $K^{-1}$ and define them for each of the $c_m$ channels. Every model channel is then convolved with the corresponding kernels using FFTs. The binning to model channels is only used in the minor cycles. In the major cycles, the residual of \cref{eq:major} is computed with the exact response for every data channel at its own frequency, with the sky brightness evaluated at that frequency via \cref{eq:mf-model} and the primary beam of that channel. The spectral model is therefore fitted to the data channels directly, and the binning does not introduce a spurious spectral curvature, as we verify on synthetic data in \cref{sec:synthetic}. Otherwise, the \texttt{fast-resolve} inference scheme remains unchanged. 

\subsubsection{Variational inference with \texttt{NIFTy}} \label{sec:nifty-inference}

Since the exact posterior is intractable for our problem, the minor cycles approximate the posterior $P(I|d)$ with a tractable distribution $Q(I|d)$ that minimizes the Kullback--Leibler divergence
\begin{equation} \label{eq:kl-div}
   \mathcal{D}_{\text{KL}}(Q(I|d) \| P(I|d)) = \int Q(I|d) \log \frac{Q(I|d)}{P(I|d)} dI.
\end{equation}
This turns the inference problem into an optimization task that can be solved with gradient-based methods. We use geometric variational inference (geoVI, \citealp{frank2021}) as implemented in \texttt{NIFTy}. It uses the Fisher information metric to construct a coordinate transformation in which the posterior is approximately standard normal, such that samples drawn there capture non-Gaussian features of the true posterior. As it never stores the full posterior covariance, geoVI scales to our high-dimensional problem, and its samples provide the uncertainties of all reconstructed maps.

\subsubsection{Kernel split for memory reduction} \label{sec:kernel-split}

Although the \texttt{fast-resolve} algorithm significantly speeds up the posterior inference, it remains computationally demanding for high-resolution imaging problems. The bottleneck lies in the convolution at the core of the \texttt{fast-resolve} response. A sky model of shape $(n, n)$ must be convolved with a PSF kernel of shape $(2n, 2n)$ in order to account for non-zero cross terms between different sources. Even with precomputed Fourier kernels, this requires two FFTs of shape $(2n, 2n)$, since the sky image has to be padded to the kernel shape. In the multi-frequency case, the convolution is applied once per model channel, such that the memory footprint grows rapidly and becomes prohibitive for image resolutions of several thousand pixels per dimension.

A closer inspection of the kernel reveals that the convolution output is dominated by the sharply peaked center of the PSF. A plot of the PSF kernel can be found in \cref{fig:split-kernel}. The outer parts of the kernel carry non-zero values and therefore cannot be neglected entirely, but they vary on much larger scales than the central peak. This scale separation suggests treating the two regions of the kernel independently.

We thus split the convolution into two contributions. First, we convolve the sky image with the central part of the kernel at the full image resolution. Second, we downsample both the sky image and the outer parts of the kernel, perform the convolution at this reduced resolution, and upsample the result back to the full grid. Because convolution is linear, the two outputs can simply be summed, as formalized in \cref{eq:split-conv}. This replaces the single large convolution of shape $(2n, 2n)$ by two smaller ones of shapes $(n+n_\text{c}, n+n_\text{c})$ and $(2n/z, 2n/z)$, where $n_\text{c}$ is the size of the central kernel and $z$ the downsampling factor. The values of $n_\text{c}$ and $z$ have to be chosen carefully, as they trade off the achievable memory savings against the accuracy of the approximation. \Cref{app:kernel-split} discusses this trade-off in detail and quantifies the memory savings and approximation errors.

\subsection{Transition functions} \label{sec:transition}

In this section, we describe how the multi-frequency model can be initialized starting from a converged single-frequency reconstruction. To get the single-frequency solution, we use the \texttt{aim-resolve} algorithm developed by \citet{fuchs2026}, which automatically identifies sources in the radio sky and iteratively reconstructs the sky with a multi-component model. The final model components and the optimized model parameters can then be used as the initial state for the multi-frequency inference. In this way, the optimization starts much closer to the final solution than it would from a random initialization, which stabilizes the inference and considerably speeds up the convergence of the reconstruction. 

We define two transition functions, a zoom transition that refines the spatial resolution of the extended sources and the background field, and a multi-frequency transition that randomly initializes the spectral parameters while copying the final spatial model parameters from the single-frequency solution.

\subsubsection{Zoom transition} \label{sec:zoom-transition}

The general idea of a transition function $T$ is to map the parameters $\xi_\text{prev}$ of an already converged model to the parameters $\xi_\text{new}$ of a new model,
\begin{equation}
   T: \xi_\text{prev} \rightarrow \xi_\text{new},
\end{equation}
in order to simplify the optimization of the new model by starting from a good initial state. We formulate this task as an inference problem similar to \cref{eq:me} with additive noise $n$,
\begin{equation} \label{eq:trans-me}
   I^\text{prev}_m = I^\text{new}(\xi_\text{new}) + n,
\end{equation}
in which we use the posterior mean $I^\text{prev}_m = \langle I^\text{prev} \rangle_{P_\text{prev}}$ of the previous model as data and optimize the parameters of the new model $I^\text{new}$. This can be solved with the same inference methods as described in \cref{sec:nifty-inference}. In contrast to \cref{eq:me}, we omit the response function $R$ for the zoom transition. Instead, we upsample the previous solution to the resolution of the new model, which reduces the computational cost of the optimization task. We only allow integer zoom factors, since all components are combined on the finest grid for the \texttt{fast-resolve} inference.

To perform the zoom transition for the multi-component model, we first initialize a new model with the same number of components as the previous model, but with finer spatial resolution. Then, we solve the inference problem of \cref{eq:trans-me} for all extended sources and the background field. For the point sources, which are defined on the grid of the background field, we introduce new point sources at each sub-pixel of the existing source. The new point sources keep the log-normal brightness prior of the original one, which is wide enough that unneeded sub-pixels can be suppressed later when optimizing on the radio data. This multi-step procedure ensures that the separation of the components is preserved during the transition process.

Finally, we put together the parameter vectors of the individual components and use them as a starting point for the optimization of the new model on the radio data. In this way, we do not need to restart the full optimization of the new model from scratch and can directly benefit from its better resolution to further improve the reconstruction quality.

\subsubsection{Multi-frequency transition} \label{sec:mf-transition}

Having obtained a converged single-frequency reconstruction at the desired spatial resolution, we now extend this solution to multiple frequencies. According to \cref{eq:mf-model}, the multi-frequency model is defined relative to a reference frequency $\bar{\nu}$, which is typically chosen to be the frequency of the single-frequency solution. Therefore, we can directly copy the final spatial model parameters from the single-frequency solution to the multi-frequency sky brightness at the reference frequency $I(x, \bar{\nu})$. The spectral parameters $\alpha(x)$, $\beta(x)$, and $\delta(x,\nu)$, on the other hand, are randomly initialized.

This allows us to start the inference of the multi-frequency model with a good initial state for the spatial model parameters, which significantly stabilizes the optimization and leads to faster convergence. The multi-frequency transition can be applied after the zoom transition, but also directly after the single-frequency solution of \texttt{aim-resolve} if no further refinement of the spatial resolution is desired. Moreover, this setup allows us to fit the single-frequency model only to a subset of the data channels and switch to the full radio data for the multi-frequency inference.

\section{Applications} \label{sec:applications}

We now apply our method to an L-band (856--1712\,MHz) MeerKAT \citep{jonas2016} observation of the radio galaxies ESO137-006 and ESO137-007. After describing the data and validating the method on synthetic data with a known ground truth, we present the multi-frequency reconstruction of the real data and a spectral analysis of the two galaxies.

\subsection{Data preparation and primary beam model} \label{sec:data}

The observation was carried out with all 64 MeerKAT antennas using the 4k mode of the SKARAB correlator, recording full polarization across 4096 frequency channels for a total on-source time of 14 hours. The initial flagging and transfer calibration of the raw data were performed with the \texttt{CARACal} pipeline \citep{jozsa2020}.

Following \citet{ramatsoku2020}, the data were averaged from 4096 to 1024 frequency channels and split into two sub-bands that are relatively free of radio-frequency interference: the LO band (961--1145\,MHz) and the HI band (1295--1503\,MHz). Both sub-bands were phase self-calibrated, using \texttt{WSClean} multi-scale \texttt{CLEAN} \citep{offringa2017} for imaging and \texttt{CubiCal} \citep{kenyon2018} for calibration. 
Since the visibility weights were constant within each channel and did not reflect the noise level of the data, we rescaled them per channel. This correction and an additional noise scaling inferred during the reconstruction are described in \cref{app:weights}.
The two sub-bands span about 200\,MHz each and comprise 220 and 248 channels, as listed in \cref{tab:frequencies}.

\begin{table}[h]
\caption{Model frequencies and details on the MeerKAT observation.}
\label{tab:frequencies}
\centering
\small\setlength{\tabcolsep}{4pt}
\begin{tabular}{l c c c}
\hline\hline
\noalign{\vskip 4pt}
Model freq [MHz] & Data freq [MHz] & $N_\text{channels}$ & $N_\text{rows}$ \\
\noalign{\vskip 4pt}
\hline
\noalign{\vskip 4pt}
   985, 1030, 1076, 1122 & 961--1145 & 220 & 4598424  \\
   1322, 1373, 1425, 1477 & 1295--1503 & 248 & 4598424 \\
\noalign{\vskip 2pt}
\hline
\end{tabular}
\end{table}

To account for the primary beam of MeerKAT, we used the \texttt{JimBeam} model of the \texttt{katbeam} package\footnote{\url{https://github.com/ska-sa/katbeam}}, which describes the Stokes~I beam as the mean of the power patterns of the two linear feeds $p \in \{\text{H}, \text{V}\}$,
\begin{equation} \label{eq:jimbeam}
   B(x, \nu) = \frac{1}{2} \sum_{p} f^2\big(r_p(x, \nu)\big), \qquad f(r) = \frac{\cos(\pi c\, r)}{1 - 4 c^2 r^2},
\end{equation}
with the cosine-taper aperture pattern $f$ and $c \approx 1.189$, such that the beam drops to one half at $r = 1/2$. The radius $r_p$ is the angular distance from the beam center in units of the measured, frequency-dependent full width at half maximum (FWHM) of each feed \citep{condon2016}. Across our frequency range, the FWHM decreases from about $89\arcmin$ at 1000\,MHz to about $59\arcmin$ at 1450\,MHz, which is considerably smaller than the $2\degr \times 2\degr$ field we reconstructed.

\subsection{Validation on synthetic data} \label{sec:synthetic}

Before applying the method to the data, we assess how accurately it recovers the spectra and how well calibrated their uncertainties are by reconstructing synthetic data with a known ground truth. The ground truth has the spatial structure of the single-frequency reconstruction of the real data and contains the same model components as the reconstruction in \cref{sec:imaging}. Its spectral index and curvature were drawn from the prior, and the deviation term was set to zero. From this sky, we computed visibilities for every data channel at its exact frequency, with the real $uv$ coverage, the primary beam of each channel, and Gaussian noise at the noise level of the real data. To reduce computational costs, we used 10\% of the visibility rows with correspondingly increased weights and a resolution of $1536 \times 1536$ pixels. The synthetic data were then reconstructed with the same model and inference schedule as the real data.

\begin{figure*}
\centering
   \includegraphics[width=17cm]{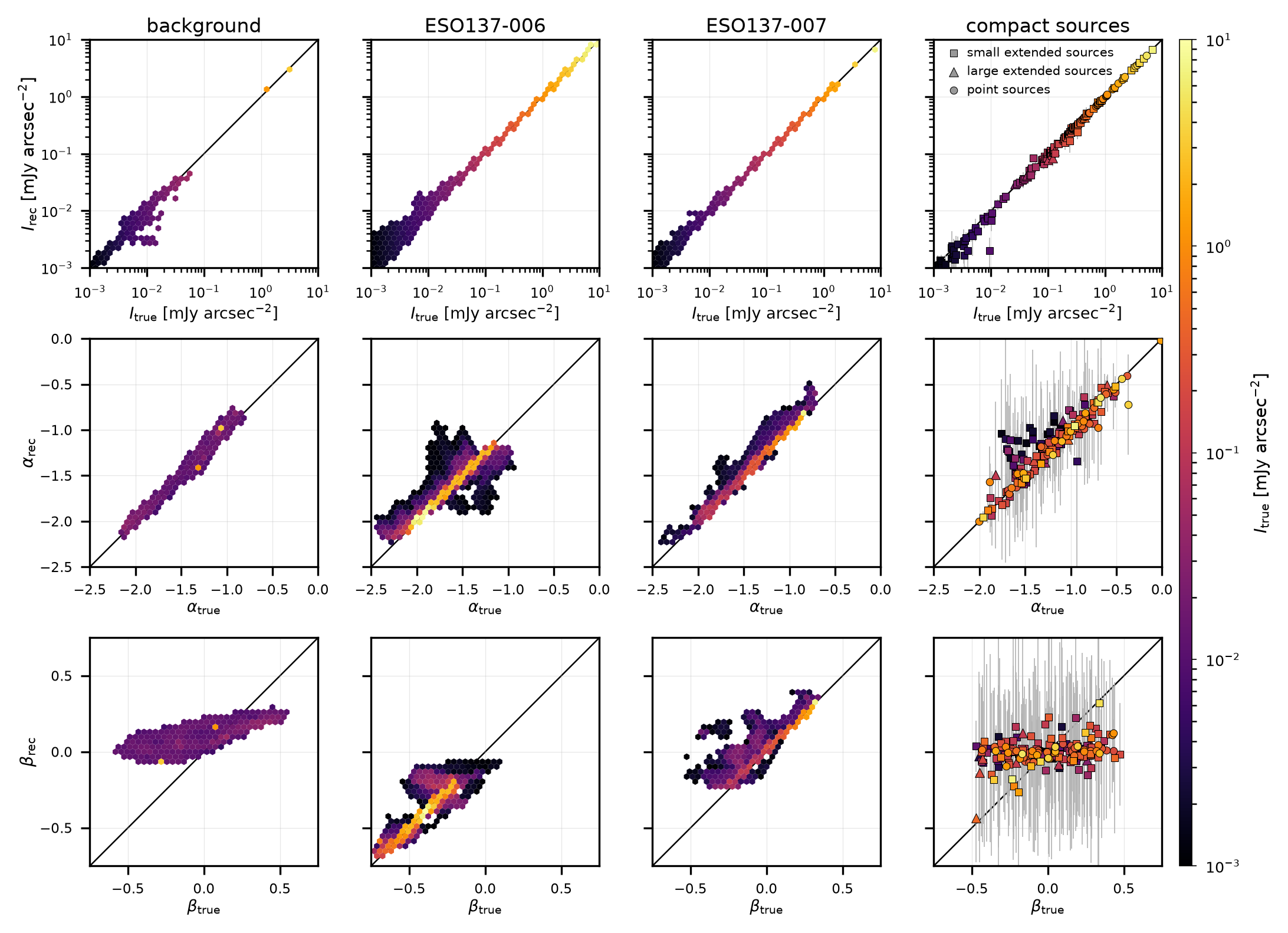}
   \caption{Recovered against true sky brightness at the reference frequency of 1030\,MHz (top), spectral index (middle), and spectral curvature (bottom) in the synthetic test. For the background, ESO137-006, and ESO137-007, the pixels are binned into cells colored by the highest true sky brightness among their pixels. For the small and large extended sources and the point sources, each marker represents one source, with its posterior standard deviation as error bar. Only pixels and sources with a true sky brightness above $10^{-3}$\,mJy\,arcsec$^{-2}$ are shown. Perfect recovery lies on the diagonal, whereas a horizontal distribution indicates a parameter that follows the prior, as for the curvature of the background and the compact sources. The corresponding maps are shown in \cref{fig:synthetic-maps}.}
   \label{fig:synthetic-overview}
\end{figure*}

\Cref{fig:synthetic-overview} compares the recovered and the true sky brightness, spectral index, and curvature of all components. For the two galaxies, the spectral index and curvature are recovered accurately and without significant bias in their bright parts, which confirms that the mapping of the data channels to the model frequencies does not introduce spurious curvature. Toward their faint edges, the errors grow gradually, which causes the scatter of the faintest pixels in \cref{fig:synthetic-overview}. Even there, the recovered maps in \cref{fig:synthetic-maps} still follow the true structure. The largest deviations lie in the faint extensions at the lower right of ESO137-006 and at the faint end of the tail of ESO137-007, where the curvature is overestimated. For the background, the spectral index is recovered without significant bias, so its unphysical values in the real data mentioned in \cref{sec:results} are unlikely to be caused by the method itself, whereas its curvature is driven by the prior. For the compact sources, the flux and the spectral index of the brighter sources are recovered well, whereas their curvature largely follows the prior. The posterior uncertainties of the spectral index are too small, by a factor of about 1.5 for ESO137-006 and 3.5 for ESO137-007. This is a known property of variational inference, and the standard deviations from six samples are themselves uncertain by about 30\%. As the synthetic data contain no calibration errors, the real-data uncertainties are likely underestimated at least as much. More details, including the recovered maps of the galaxies and the background as well as a quantitative assessment of the errors of all components, are given in \cref{app:synthetic}.

\subsection{Prior model setup and inference schedule} \label{sec:imaging}

\begin{figure*}
\centering
   \includegraphics[width=17cm]{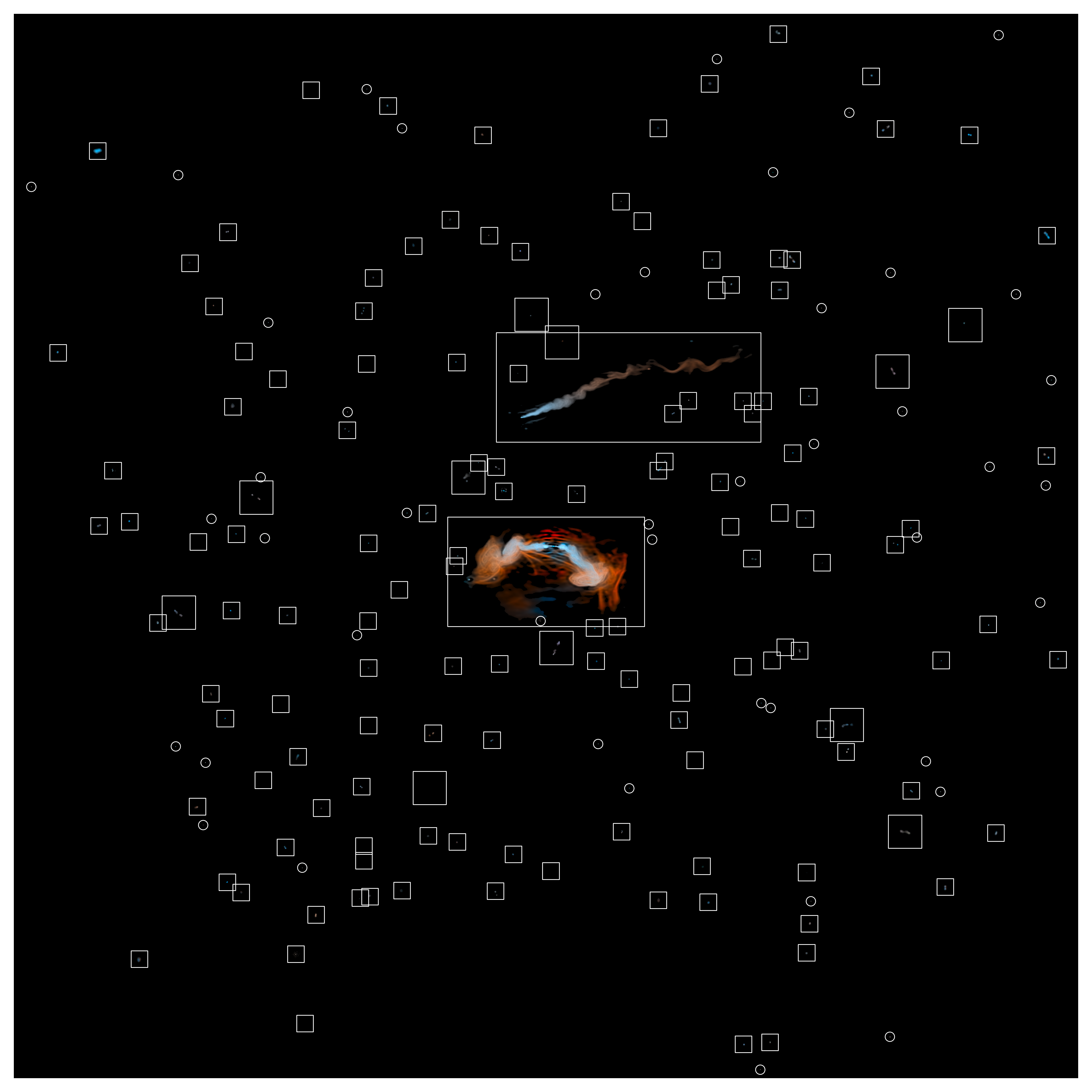}
   \caption{Multi-frequency reconstruction of the ESO137-006 MeerKAT observation using the M\&M prior model on a total FOV of $2\degr \times 2\degr$. Extended sources and point sources are marked by boxes and circles, respectively. Following \citet{scheel2023}, the eight model frequencies (985--1477\,MHz) are mapped to visible wavelengths, from red for the lowest to blue for the highest frequency. The resulting color of each pixel is computed with the color-matching functions of the human eye, such that the image shows how the radio emission would appear as visible light. The brightness of each pixel shows the total flux on a logarithmic scale and the color the spectral shape. Emission with a spectral index of $\alpha \approx -1$ appears white, while flatter spectra appear blue and steeper spectra red. Emission below $0.005$\,mJy\,arcsec$^{-2}$ at 1030\,MHz is shown in black.}
   \label{fig:sky-rgb}
\end{figure*}

\begin{figure*}
\centering
   \includegraphics[width=17cm]{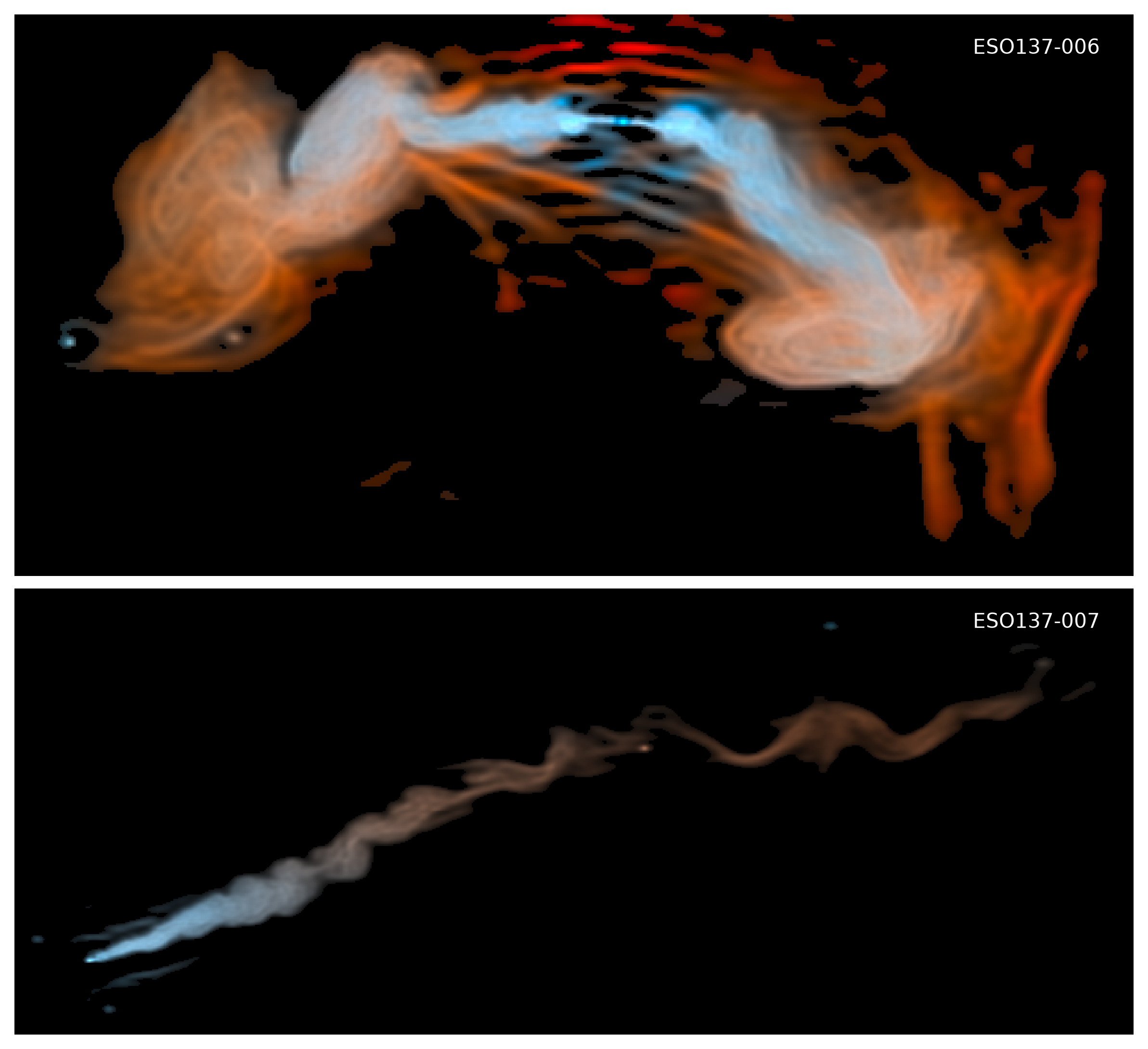}
   \caption{Multi-frequency reconstructions of the galaxies ESO137-006 and ESO137-007. The images are cutouts of the corresponding model components, such that the galaxies are shown without most of the diffuse background and other sources in the FOV. As in \cref{fig:sky-rgb}, the color indicates the spectral shape, ranging from blue for flatter to red for steeper spectra. The changing colors reveal how the spectra steepen from the core and jets toward the fainter ends of the radio lobes of ESO137-006 and from the head along the tail of ESO137-007. Emission below $0.01$\,mJy\,arcsec$^{-2}$ (ESO137-006) and $0.005$\,mJy\,arcsec$^{-2}$ (ESO137-007) at 1030\,MHz is shown in black.}
   \label{fig:cs-rgb}
\end{figure*}

Turning to the real data, we first set up the multi-frequency and multi-component (M\&M) prior model. Due to the large number of sources in this wide-field observation, it is infeasible to define the individual components by hand. Instead, we used the \texttt{aim-resolve} algorithm \citep{fuchs2026} to set them up automatically. Starting from an initial reconstruction, the method iteratively detects sources and adds them to the generative model. To run the method efficiently, we performed it at a reduced resolution of $1536 \times 1536$ pixels and at a single frequency of 1030\,MHz. After five iterations of the method, we used the resulting multi-component model and its reconstructions as the starting point for the high-resolution multi-frequency inference. The extended sources and point sources identified by the \texttt{aim-resolve} algorithm are shown in \cref{fig:sky-rgb} as boxes and circles, respectively. The hyper-parameters of all components are given in \cref{app:params}.

\begin{table}[b]
\caption{M\&M prior model components.}
\label{tab:components}
\centering
\small\setlength{\tabcolsep}{4pt}
\begin{tabular}{l c c c}
\hline\hline
\noalign{\vskip 4pt}
Component & FOV & Resolution & $N_\text{sources}$ \\
\noalign{\vskip 4pt}
\hline
\noalign{\vskip 4pt}
   Background & $2\degr \times 2\degr$ & $3072 \times 3072$ & 1 \\
   ESO137-006 & $22.2\arcmin \times 12.3\arcmin$ & $568 \times 316$ & 1 \\
   ESO137-007 & $29.8\arcmin \times 12.3\arcmin$ & $764 \times 316$ & 1 \\
   Extended sources & $3.75\arcmin \times 3.75\arcmin$ & $96 \times 96$ & 11 \\
   & $1.88\arcmin \times 1.88\arcmin$ & $48 \times 48$ & 131 \\
   Point sources & $4.69\arcsec \times 4.69\arcsec$ & $2 \times 2$ & 44 \\
\noalign{\vskip 2pt}
\hline
\end{tabular}
\end{table}

With the individual model components at hand, we applied the two transition functions introduced in \cref{sec:transition}. First, we zoomed all components of the model by a factor of two, reaching a total resolution of $3072 \times 3072$ pixels. For each component, we initially fitted the new model on the upsampled final reconstruction of \texttt{aim-resolve} and then continued the reconstruction on the real MeerKAT data. The FOVs and resolutions of the individual model components after the zoom transition are listed in \cref{tab:components}. Apart from the galaxies ESO137-006 and ESO137-007, all extended components share a square shape of one of two sizes for computational efficiency (see \citealt{fuchs2026} for more details). The upsampling further splits each single-pixel point source into a $2 \times 2$ block of pixels. These sub-pixels are initialized with sufficiently wide priors, such that unneeded pixels can be suppressed once the fit is continued on the real data.

Second, we extended the zoomed multi-component model to multiple frequencies by randomly initializing the spectral model components. We used the eight model frequencies listed in \cref{tab:frequencies}, four in the LO band and four in the HI band, such that each model frequency is informed by 55--63 frequency channels in data space. We ran the multi-frequency \texttt{fast-resolve} inference on a single NVIDIA H100 NVL GPU with the kernel split introduced in \cref{sec:kernel-split}, choosing a central kernel size of 768 pixels and a downsampling factor of $2$ as a trade-off between sufficient accuracy and memory consumption. The posterior was approximated with three pairs of mirrored samples (six samples in total), which was the largest number of samples that fit into the memory of the GPU for this problem size. We ran 30 major cycles, after which further optimization no longer changed the spectral index and curvature maps noticeably. A major cycle took 1.6--3.5\,h with a peak GPU memory of about 88\,GB, and the full multi-frequency inference took about 3 days. A comparison of different central kernel sizes and downsampling factors can be found in \cref{app:kernel-split}.

\subsection{Multi-frequency imaging results} \label{sec:results}

\Cref{fig:sky-rgb} shows the multi-frequency reconstruction obtained after the full inference, with all model components except the background. Here and in the following, all maps show the posterior mean of our six posterior samples. To display the spatial and spectral behavior in a single image, we followed \citet{scheel2023} and mapped the eight model frequencies onto visible wavelengths, with the brightness showing the total flux and the color the spectral shape, as detailed in the caption of \cref{fig:sky-rgb}. The individual sources show a wide range of different colors, reflecting the variety of their spectral behavior.

\Cref{fig:cs-rgb} shows the reconstructions of the two galaxies ESO137-006 and ESO137-007 in more detail. The images are cutouts of the isolated model components, which allows us to inspect the galaxies without most of the diffuse background and other sources in the FOV. The color encoding reveals the spectral behavior of the two galaxies, changing from the core and jets toward the ends of the radio lobes of ESO137-006 and from the head along the tail of ESO137-007.

\Citet{roth2024} reconstructed the same field at a single frequency with the \texttt{fast-resolve} framework. They introduced two separate model components for ESO137-006 and ESO137-007 by hand and a third component for the remaining FOV. Our reconstructions extend this work to multiple frequencies and replace the two hand-placed components by many automatically placed components for the various sources, added on top of a background component that is active across the entire FOV.

\begin{figure*}
\centering
   \includegraphics[width=17cm]{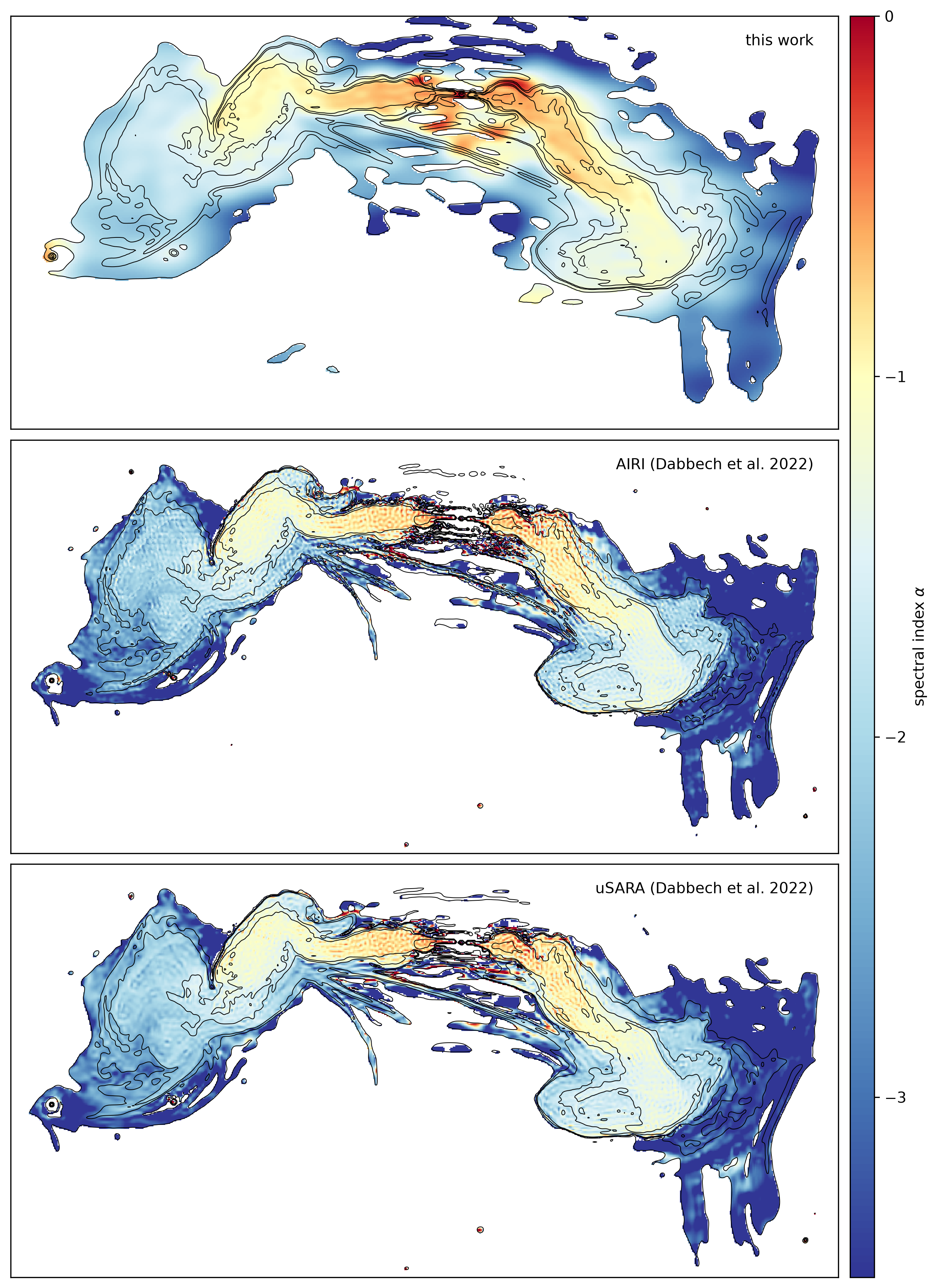}
   \caption{Spectral index maps of ESO137-006 at the pointing center. From top to bottom, the panels show the posterior mean of our reconstruction and the post-processed, beam-corrected \texttt{AIRI} and \texttt{uSARA} maps from \citet{dabbech2022}. All maps show spectra that steepen from the jets toward the outer lobes, with small-scale fluctuations in the post-processed maps. The maps are shown where the sky brightness exceeds $0.01$\,mJy\,arcsec$^{-2}$ at 1030\,MHz, or in the lower sub-band for \texttt{AIRI} and \texttt{uSARA}, with contours at $0.01$, $0.05$, $0.1$, $0.5$, $1$, and $5$\,mJy\,arcsec$^{-2}$.}
   \label{fig:c1-alpha}
\end{figure*}

\begin{figure*}
\centering
   \includegraphics[width=17cm]{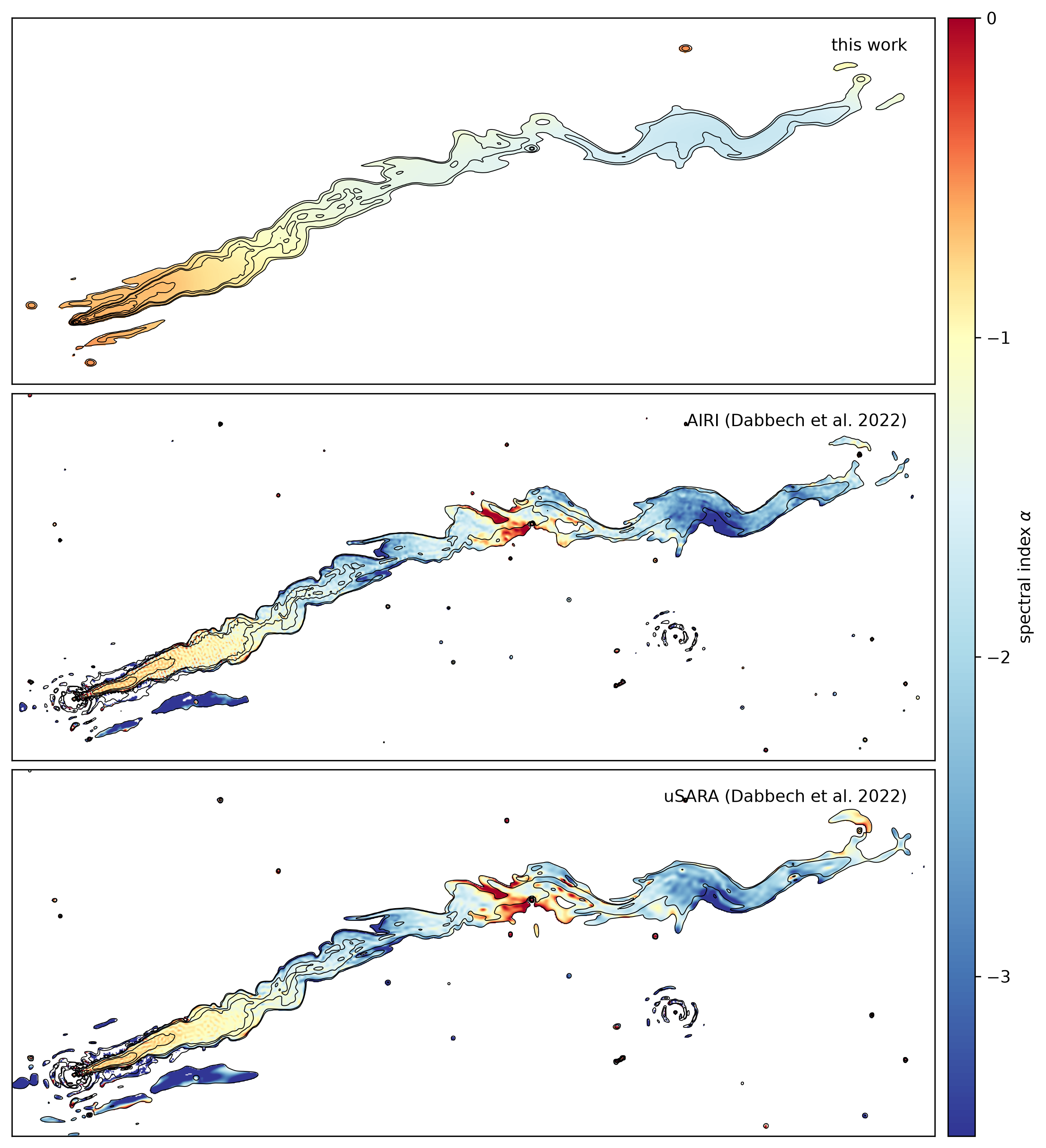}
   \caption{Spectral index maps of ESO137-007 north of the pointing center. From top to bottom, the panels show the posterior mean of our reconstruction and the post-processed, beam-corrected \texttt{AIRI} and \texttt{uSARA} maps from \citet{dabbech2022}. All maps show a steepening of the spectral index along the tail, which appears as a smooth gradient in our map. The maps are shown where the sky brightness exceeds $0.005$\,mJy\,arcsec$^{-2}$ at 1030\,MHz, or in the lower sub-band for \texttt{AIRI} and \texttt{uSARA}, with contours at $0.005$, $0.01$, $0.05$, $0.1$, $0.5$, $1$, and $5$\,mJy\,arcsec$^{-2}$.}
   \label{fig:c2-alpha}
\end{figure*}

Similar to the reconstructions of \citet{roth2024}, our maps are affected by calibration artifacts, which mainly appear as additional synchrotron threads north of the core of ESO137-006. The flexible prior models of \texttt{NIFTy} can make our reconstructions more sensitive to suboptimal calibration of the data. However, the additional background component captures many of these artifacts, leading to a cleaner reconstruction of the ESO137-006 component. This is also reflected in the spectrum of the background. Within the FWHM of the beam, its spectral index is unphysically high, with $\alpha^{\text{b}} \simeq +0.5$ to $+2$. It therefore mainly absorbs spectral systematics, most likely from calibration errors, rather than describing sky emission. On synthetic data without such errors, its spectral index is recovered without significant bias, as shown in \cref{sec:synthetic}. 

In \citet{roth2024}, the recovered sky brightness distributions are further compared to the reconstructions of \citet{dabbech2022}, which were obtained using compressed sensing. Since our reconstructions are quite close to the ones of \citet{roth2024}, we do not repeat this comparison here.

\subsubsection{Spectral index} \label{sec:comparison}

\begin{figure*}
\centering
   \includegraphics[width=17cm]{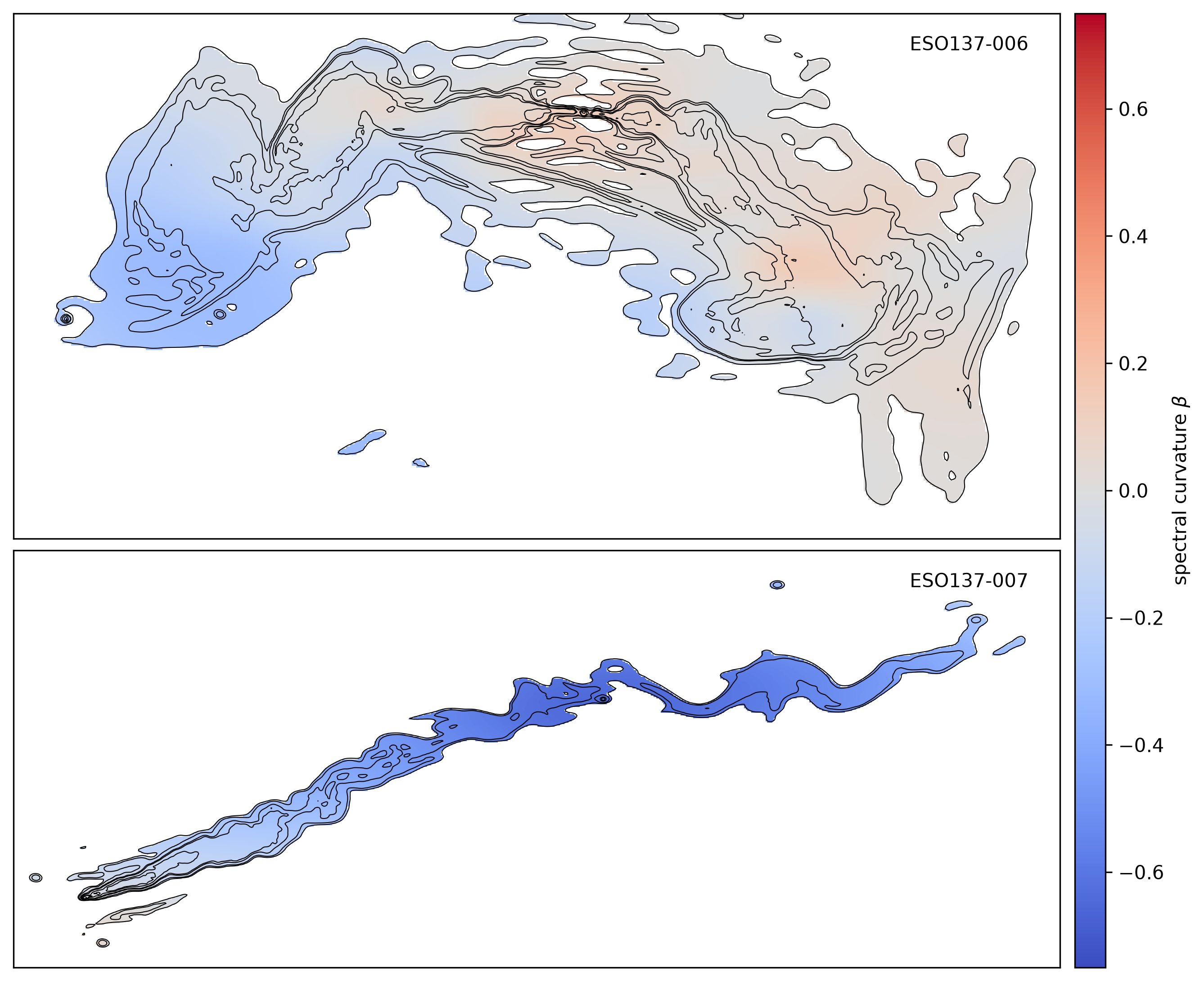}
   \caption{Spectral curvature maps of ESO137-006 and ESO137-007, cut out from the corresponding model components. Negative values (blue) mark spectra that steepen toward higher frequencies, positive values (red) spectra that flatten. The maps are shown where the sky brightness at 1030\,MHz exceeds $0.01$ (ESO137-006) and $0.005$\,mJy\,arcsec$^{-2}$ (ESO137-007), with the contours of \cref{fig:c1-alpha,fig:c2-alpha}.}
   \label{fig:cs-curvature}
\end{figure*}

The main addition of our multi-frequency reconstruction is the spectral behavior of the two galaxies, shown by the spectral index maps in the upper panels of \cref{fig:c1-alpha,fig:c2-alpha}. In ESO137-006, the spectral index is flattest at the core and jets and steepens toward the ends of the radio lobes. In ESO137-007, it steepens from the head along the tail. As the spectral index has its own correlation structure inferred from the data, it can vary on different spatial scales than the sky brightness. Where the data provide no constraints, the maps are driven by the prior.

To assess these maps, we compare them to the results of other methods. \Citet{dabbech2022} used the same data and sub-bands to image ESO137-006 with \texttt{WSClean} \citep{offringa2017} and two convex optimization algorithms with different regularizers, both introduced by \citet{terris2022}. While \texttt{uSARA} is a variant of \texttt{SARA}, which promotes sparsity in several wavelet bases at once, \texttt{AIRI} replaces this handcrafted regularizer with a neural-network denoiser trained on astronomical images. For both regularizers, the resulting images have a resolution of $4096 \times 4096$ pixels at a FOV of $1.91\degr \times 1.91\degr$ and show significant improvements in image quality over those of \texttt{WSClean}. \Citet{dabbech2022} derived their spectral index maps for ESO137-006 in a post-processing step, combining the two images at the respective band-center frequencies to compute a power law at each pixel.

Since \citet{dabbech2022} published their full reconstructions at each sub-band as \texttt{FITS} files, we recomputed their spectral index maps for both galaxies. As their images are not corrected for the primary beam, we first divided them by the beam model of \cref{eq:jimbeam} at each sub-band frequency. This changes the spectral index by less than $0.1$ for ESO137-006, but raises it by $0.25$ at the head to $1.25$ at the end of the tail of ESO137-007, which lies farther from the pointing center. \Cref{fig:c1-alpha,fig:c2-alpha} compare the resulting maps to ours. All three reconstructions show the same overall trend, but the \texttt{uSARA} and \texttt{AIRI} maps are steeper in most of the emission, increasingly so toward fainter regions. In ESO137-006, they give $\alpha \simeq -0.9$ instead of $-0.7$ in the jets and $-3.5$ to $-4$ instead of $-2.5$ to $-3$ in the outer right lobe, and along the tail of ESO137-007, they are steeper by about $0.3$ on average, from about $0.15$ at the head to more than $0.5$ farther along the tail. As all reconstructions use the same calibrated data, the differences arise in the imaging, where residual calibration errors can also affect the methods differently. Both spectral indices describe the slope at about 1.2\,GHz, but the post-processed maps derive it from two independently reconstructed sub-band images, so that imaging errors in either image directly enter the slope. Our spectral index is reconstructed jointly from all data channels as the least-squares slope over all eight model frequencies, which makes it less sensitive to such errors. In the faint outer regions, however, our spectral index is also less certain and can be pulled toward the prior mean, as the synthetic test in \cref{sec:synthetic} showed.

At the same time, the \texttt{uSARA} and \texttt{AIRI} maps show more individual sources. This is partly due to their higher resolution, and partly because our maps only display the spectral index of the model components that describe the two galaxies. In addition, the GP prior of our background and extended components is not very sensitive to point sources, such that faint point sources without a dedicated model component are not captured well.

\subsubsection{Spectral curvature} \label{sec:curvature}

Beyond the spectral index, our spectral model directly provides the spectral curvature, shown in \cref{fig:cs-curvature}. Such curvature maps cannot be obtained from the reconstructions of \citet{dabbech2022}. Two sub-band images constrain only the reference brightness and the spectral index of a power law at each pixel. ESO137-006 shows a smooth, large-scale pattern with mildly positive curvature of $\beta \simeq +0.1$ to $+0.15$ around the jets and in the inner right lobe and negative curvature of $\beta \simeq -0.2$ to $-0.3$ in the left lobe. ESO137-007, in contrast, shows a curvature close to zero at the head that becomes increasingly negative over most of the tail. The uncertainties of all maps of both galaxies, computed as pixel-wise standard deviations of the posterior samples, are shown in \cref{app:uncertainties}. Zoomed views of the brightest small extended sources are shown in \cref{fig:tiles-rgb}, with their spectral index and curvature maps in \cref{fig:tiles-alpha,fig:tiles-curvature}.

\subsection{Spectral analysis of ESO137-006 and ESO137-007} \label{sec:analysis}

We now analyze the spectra of ESO137-006 and ESO137-007 in more detail. All quantities in this analysis are computed for each posterior sample, and we report their mean and standard deviation over the samples. As our synthetic test in \cref{sec:synthetic} showed, the actual uncertainties are larger than these standard deviations. According to this test, the spectral index is reliable down to about $10^{-3}$ of the peak brightness of each galaxy, whereas the curvature becomes increasingly uncertain below about $10^{-2}$ of the peak.

\subsubsection{ESO137-006} \label{sec:c1-analysis}

The curvature map of ESO137-006 in \cref{fig:cs-curvature} shows both signs of curvature in the lobes. While negative curvature indicates aged plasma, positive curvature is not expected from a single aging electron population and can instead arise from the superposition of electron populations with different spectral shapes \citep{tribble1993}. Such a superposition can arise from plasma of different ages along the line of sight or from the local re-energization of part of the plasma, for example by compression in the interaction with the surrounding intracluster medium \citep{ensslin2001}. 

In the first analysis of these MeerKAT data, \citet{ramatsoku2020} detected previously unknown collimated synchrotron threads linking the lobes of the radio galaxy. While such filaments are usually observed inside the radio lobes, here they are found outside the main body of the radio galaxy, connecting the two radio lobes at least in projection. For the most prominent of these threads, CST1, they analyzed the profile of the spectral index and the sky brightness along the filament using post-processed spectral index maps from two \texttt{CLEAN} reconstructions at the two sub-bands of the MeerKAT data.

\begin{figure}[t]
  \resizebox{\hsize}{!}{\includegraphics{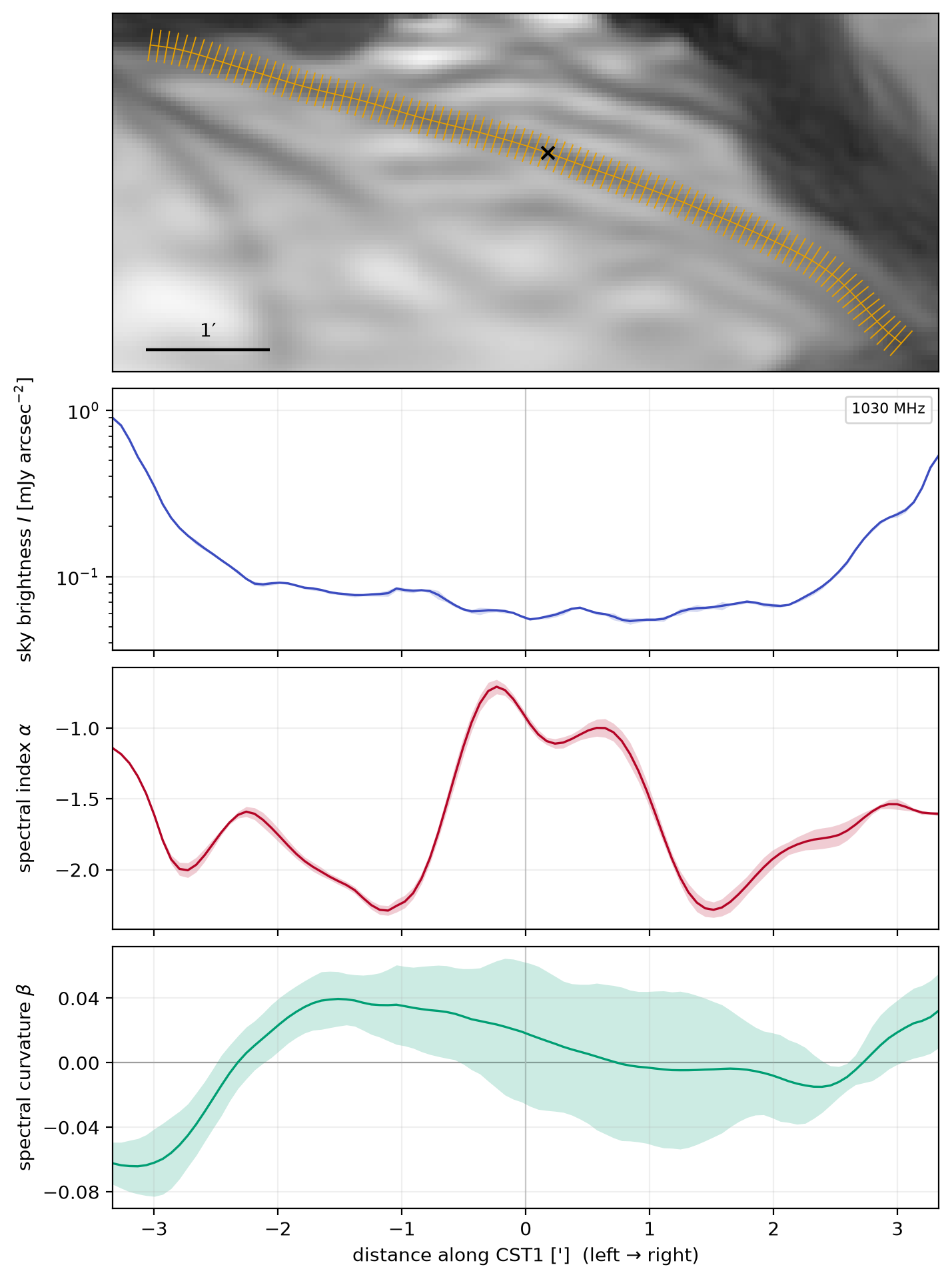}}
  \caption{Profiles along the CST1 thread of ESO137-006. The upper panel shows the sky brightness at the reference frequency of 1030\,MHz together with the slices, which are perpendicular to the thread, extend $\pm8\arcsec$ to both sides, and span $\pm3.3\arcmin$ around its middle (cross). Below, from top to bottom, the panels show the mean sky brightness at 1030\,MHz and the spectral index and curvature weighted by the sky brightness across each slice, together with their $1\sigma$ uncertainties.}
  \label{fig:c1_profiles}
\end{figure}

Here, we repeated this analysis with our reconstruction. We placed slices perpendicular to the filament and computed the mean sky brightness and the brightness-weighted mean spectral index and curvature across each slice. \Cref{fig:c1_profiles} shows the resulting profiles of the sky brightness at the reference frequency, the spectral index, and the spectral curvature along the filament. The slices, whose exact locations are shown in the upper panel, span the full filament between the two lobes of the galaxy. The vertical lines in the lower panels mark the middle of the thread, indicated by the cross in the upper panel. The radio spectrum of CST1 varies considerably along the thread, with spectral indices between $\alpha \simeq -0.7$ and $-2.3$, but is steep on average with $\alpha \simeq -1.7$, in agreement with the average of $\alpha = -1.8 \pm 0.3$ between 1030 and 1398\,MHz found by \citet{ramatsoku2020}. The spectral curvature is close to zero along the entire thread, with $|\beta| \lesssim 0.06$ and uncertainties much smaller than the prior width of $0.3$. The spectrum of CST1 is thus well described by a power law within the observed band.

\subsubsection{ESO137-007} \label{sec:c2-analysis}

\begin{figure*}
\centering
  \includegraphics[width=17cm]{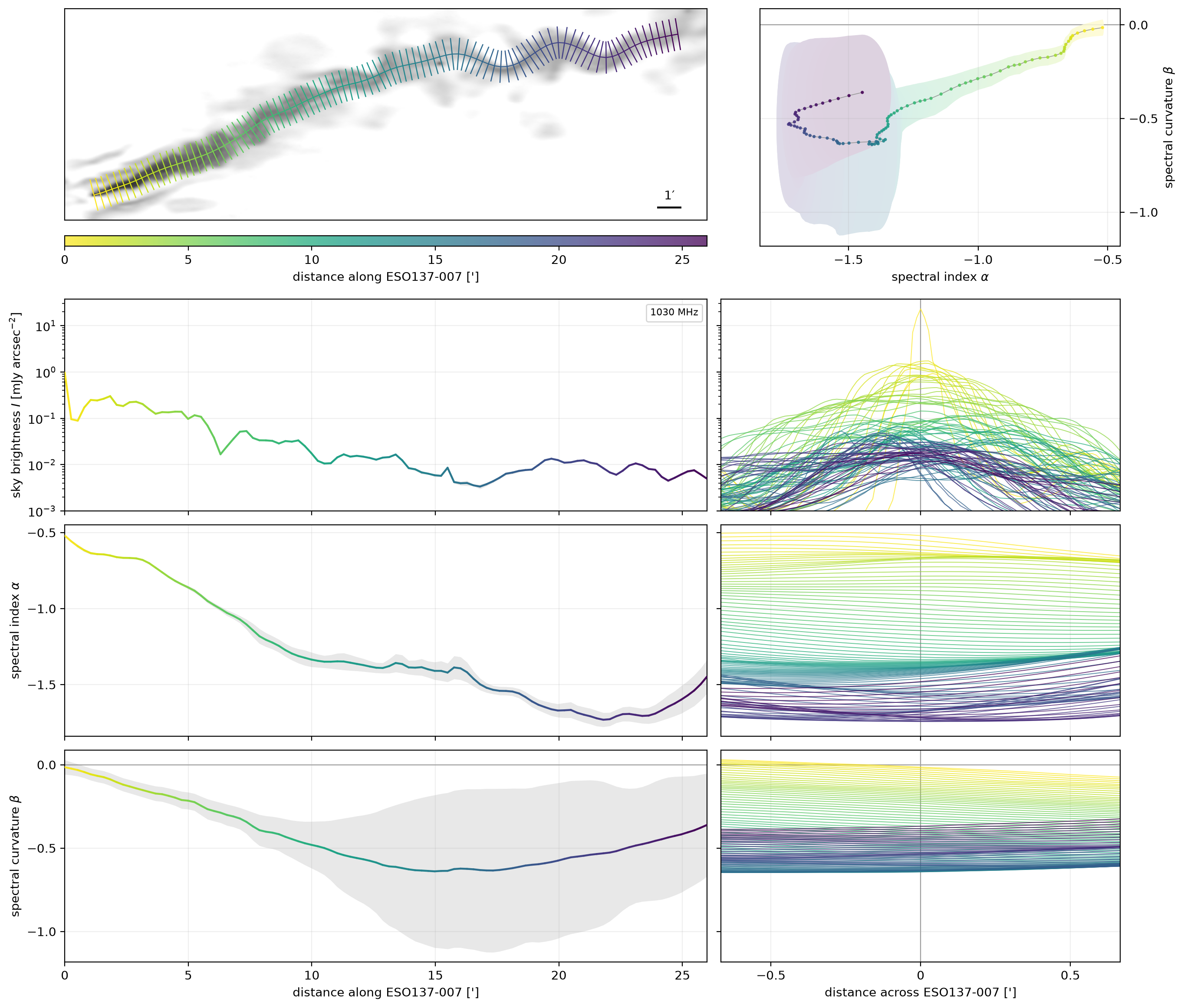}
  \caption{Profiles along and across the head-tail galaxy ESO137-007. The upper left panel shows the sky brightness at the reference frequency of 1030\,MHz together with the slices, which are perpendicular to the ridge of the tail and extend $\pm40\arcsec$ to both sides. The slices and all profiles are colored according to their distance from the head of the galaxy. The upper right panel compares the spectral curvature to the spectral index of each slice along the tail, with the $1\sigma$ uncertainties of both quantities as shaded regions. Below, from top to bottom, the sky brightness at 1030\,MHz, the spectral index, and the spectral curvature are shown along the tail in the left column and across it in the right column. Along the tail, each value is the mean across a slice, weighted by the sky brightness for $\alpha$ and $\beta$, with the $1\sigma$ uncertainty as a gray band. Across the tail, each line corresponds to one slice.}
  \label{fig:c2_profiles}
\end{figure*}

As for ESO137-006, we investigated the spectral behavior of ESO137-007 by placing slices along the head-tail galaxy. The lower left panels of \cref{fig:c2_profiles} show the resulting profiles of the sky brightness, spectral index, and curvature along the tail. The spectral index steepens from $\alpha \simeq -0.5$ at the head to $\alpha \simeq -1.7$ at about $22\arcmin$, with a plateau between about $10\arcmin$ and $16\arcmin$, and flattens slightly over the last few arcminutes. At the same time, the spectral curvature decreases from about zero at the head to $\beta \simeq -0.6$ at about $15\arcmin$ and then rises again toward the end of the tail. Beyond about $12\arcmin$, where the tail lies well below $10^{-2}$ of its peak brightness, however, its uncertainty grows to $\sigma_\beta \simeq 0.3$--$0.5$. In contrast to these gradual spectral trends, the mean sky brightness drops by about two orders of magnitude along the tail. 

The upper right panel of \cref{fig:c2_profiles} plots the curvature of each slice against its spectral index. Over the first ${\sim}10\arcmin$ of the tail, the curvature decreases almost linearly with the spectral index and continues to decrease along the plateau of the spectral index. While an increasingly curved spectrum is expected from spectral aging of a single electron population \citep{jaffe1973}, the curvature then levels off and rises again while the spectral index keeps steepening. Over the last few arcminutes, the spectral index also flattens again, such that the track turns back toward flatter and less curved spectra. Although a re-energization of electrons cannot be ruled out, this behavior should be interpreted with caution. Beyond about $12\arcmin$, where it occurs, the tail is faint, at about $10^{-3}$ of its peak brightness. The curvature is only weakly constrained there, with uncertainties comparable to the prior width. Moreover, our synthetic test overestimated the curvature in this part of the tail, which could mimic such a flattening. In addition, the beam correction changes the spectral index by more than 1 at the end of the tail, such that small errors of the beam model affect the spectral index and curvature there.

In addition to the variation along the tail, we also examined the structure across it. For each of the slices in \cref{fig:c2_profiles}, we extracted the transverse profiles of the sky brightness, the spectral index, and the spectral curvature, which are shown in the lower right panels of \cref{fig:c2_profiles}. The brightness profiles peak near the middle of each slice and fall off toward the sides of the tail. They are narrow and bright close to the head of the galaxy and become broader and fainter with increasing distance along the tail. In contrast, the spectral index and curvature profiles vary only weakly across the tail, although the sky brightness varies by more than an order of magnitude within each slice. Within the resolution of our spectral maps, the spectral behavior thus mainly varies with the distance along the tail, which is also visible in \cref{fig:c2-alpha}. This largely monotonic steepening with distance is consistent with the spectral aging of the relativistic electron population \citep{jaffe1973}. As the electrons travel farther away from the active core, radiative energy losses deplete the high-energy end of their distribution and progressively steepen the synchrotron spectrum \citep{condon2016}.

\section{Conclusions}

In this work, we applied generative models with explicit spatial and spectral behavior to radio interferometric data. We extended the multi-component approach of \texttt{aim-resolve} \citep{fuchs2026}, which separately describes point sources, extended sources, and diffuse background emission, to multiple frequencies with explicit spectral models for each component. To keep the inference efficient and to reach high spatial resolutions even for large datasets, we further extended the \texttt{fast-resolve} algorithm to the multi-frequency setting.

On synthetic data resembling the MeerKAT observation, the method recovered the spectral index and curvature of the two radio galaxies ESO137-006 and ESO137-007 and the spectral index of the brighter compact sources without significant bias. The mapping of the data channels to the model frequencies did not introduce spurious curvature. The curvature of the compact sources, in contrast, largely follows the prior, and the posterior uncertainties of the spectral index are underestimated by a factor of about 1.5--3.5, in line with the known tendency of variational inference to underestimate uncertainties.

To demonstrate our method, we applied it to an L-band (856--1712\,MHz) MeerKAT observation of the radio galaxies ESO137-006 and ESO137-007 and their surroundings. In addition to the sky brightness, we obtained spectral index and curvature maps for each model component, along with uncertainty estimates from the posterior samples. We compared our results to the spectral index maps of \citet{dabbech2022}, which were obtained in a post-processing step after single-frequency imaging with two convex optimization algorithms. By constraining the spectral behavior jointly with all data channels, we obtained spectral index maps without the independent errors of separately reconstructed sub-band images, while the overall trends agree with the beam-corrected maps of \citet{dabbech2022}. 

Using the posterior samples of the spectral index and curvature, we performed a spectral analysis of the galaxies ESO137-006 and ESO137-007. For the most prominent collimated synchrotron thread of ESO137-006, we re-evaluated the profile of the spectral index and the sky brightness along the filament similarly to \citet{ramatsoku2020}, with comparable results. Its spectrum is steep and shows no significant curvature, such that it is essentially a power law within the observed band. For the head-tail galaxy ESO137-007, we observed a largely monotonic steepening of the spectral index with increasing distance from the head of the galaxy, which is consistent with the aging of the relativistic electrons. The curvature of ESO137-007 decreases from about zero at the head to strongly negative values along the tail. Over the first ${\sim}10\arcmin$, it falls almost linearly with the spectral index, as expected from the radiative aging of a single electron population. Farther along the tail, the curvature rises again and the spectral index flattens. Although a re-energization of the relativistic electrons there cannot be ruled out, this part of the tail is faint and far from the pointing center, and our synthetic test overestimated its curvature there, so this behavior should be interpreted with caution.

Several extensions of the method appear promising. Our reconstruction ran on a single GPU, whose memory limits the image resolution and the number of model frequencies. Distributing the model components and frequency channels across multiple GPUs would speed up the inference and allow higher resolutions as well as a finer spectral sampling with more model frequencies.

One feature already implemented in \texttt{resolve} is unified imaging and calibration \citep{arras2019}, which is not yet available in \texttt{fast-resolve}. Integrating it into \texttt{fast-resolve} and thus into our framework could remove a large fraction of the calibration artifacts still present in the MeerKAT reconstruction. Similarly, replacing \texttt{JimBeam} with the generative MeerKAT beam model of \citet{pashapour2026}, which matches holographic measurements more closely, could further reduce beam-related errors in the spectral index and curvature maps. In addition, combining our spatio-spectral models with the polarization imaging of \citet{arras2025} could give even deeper physical insights, as the polarization traces the structure and strength of the magnetic fields in the radio galaxies as well as, via Faraday rotation measures, in the intracluster medium of the Norma cluster. Together with the spectral behavior, this would provide a more complete picture of the physical processes governing the radio-emitting plasma.

The full decoupling of the sky emission model and the instrument response allows our multi-frequency framework to be applied to a wide variety of instruments and wavelength bands, simply by exchanging the response function. Therefore, one could combine the observations of several instruments by building a spectral model spanning all the measured frequency channels. This sets the stage for future multi-instrument reconstructions across many frequency bands.

\section{Data availability}

The raw data for the MeerKAT ESO137-006 observation are publicly available via the SARAO archive: \url{https://archive.sarao.ac.za} (project ID SCI-20190418-SM-01). The multi-frequency reconstruction results and the spectral index and curvature maps are archived on Zenodo: \url{https://doi.org/10.5281/zenodo.23191082}. The multi-frequency extension of \texttt{aim-resolve} will be made publicly available on GitHub: \url{https://github.com/rifu4/aim-resolve}.

\begin{acknowledgements}

R.F., V.E., and P.F. acknowledge funding through the German Federal Ministry of Education and Research for the project ErUM-IFT: Informationsfeldtheorie für Experimente an Großforschungsanlagen (Förderkennzeichen: 05D23EO1).
V.E. also acknowledges funding through the German Federal Ministry of Education and Research for the project ErUM-IFT-2: Informationsfeldtheorie für Experimente an Großforschungsanlagen (Förderkennzeichen: 05D25EO1).

L.H. is supported by the Excellence Cluster ORIGINS, which is funded by the Deutsche Forschungsgemeinschaft (DFG, German Research Foundation) under Germany’s Excellence Strategy -- EXC-2094-390783311.

J.K. acknowledges financial support from the German Federal Ministry of Education and Research (BMBF) under grant 05A23WO1 (Verbundprojekt D-MeerKAT III).

T.E. gratefully acknowledges the financial support provided by the German Federal Ministry of Research, Technology and Space (BMFTR) in the framework of the Knowledge creates perspectives for the region!, for the project StStG -- DZA -- Aufbauphase: Deutsches Zentrum f\"ur Astrophysik, Gro{\ss}forschungszentrum in der s\"achsischen Lausitz: Aufbauphase 2026, grant number 03WSP1746.

Parts of this manuscript were written and revised with the assistance of Claude (Anthropic). All content was reviewed and verified by the authors.

\end{acknowledgements}

\bibliographystyle{aa}
\bibliography{references}

\begin{appendix}

\section{Orthogonalized spectral basis} \label{app:spectral-basis}

In this appendix, we give the explicit definitions of the spectral index, the spectral curvature, and the deviation term of the spatio-spectral model in \cref{eq:mf-model}.

We drop the component index and the spatial coordinate $x$, since all relations hold in every pixel, and let all sums run over the model frequencies $\nu_i$. At these frequencies, the logarithmic spectrum relative to the reference frequency reads
\begin{equation} \label{eq:log-spectrum}
   L_i = \ln\frac{I(\nu_i)}{I(\bar{\nu})} = \alpha\, y_i + \beta\, q_i + \delta_i ,
\end{equation}
with $y_i = \ln(\nu_i/\bar{\nu})$, $\delta_i = \delta(\nu_i)$, and the curvature basis
\begin{equation} \label{eq:q-basis-app}
   q_i = y_i^2 - k\, y_i , \qquad k = \frac{\sum_j y_j^3}{\sum_j y_j^2} .
\end{equation}
The three terms are mutually orthogonal over the model frequencies, since $\sum_i q_i\, y_i = 0$ by the choice of $k$, and the deviation term satisfies $\sum_i \delta_i\, y_i = \sum_i \delta_i\, q_i = 0$ by construction (see below). Each term is therefore the projection of $L$ onto the corresponding basis function.

The spectral index is the least-squares slope of the logarithmic spectrum through the reference point,
\begin{equation} \label{eq:alpha-def}
   \alpha = \frac{\sum_i y_i\, L_i}{\sum_i y_i^2} .
\end{equation}
Inserting \cref{eq:q-basis-app} into the smooth part of \cref{eq:log-spectrum} gives
\begin{equation} \label{eq:alpha-ref}
   \alpha\, y + \beta\, q(y) = (\alpha - k\beta)\, y + \beta\, y^2 ,
\end{equation}
so the spectral index at the reference frequency of \cref{eq:curvature} is $\alpha(\bar{\nu}) = \alpha - k\beta$. The local spectral index, $\partial \ln I / \partial y = \alpha - k\beta + 2\beta y$, equals $\alpha$ at $y = k/2$. For our eight model frequencies and $\bar{\nu} = 1030$\,MHz, we have $k \approx 0.31$. Hence, $\alpha$ is the spectral index at $\bar{\nu}\,e^{k/2} \approx 1.2$\,GHz, close to the logarithmic center of the band. A spectral index computed from the two sub-band images applies at nearly the same frequency, such that both can be compared directly in \cref{sec:comparison}.

The spectral curvature is the least-squares coefficient of the curvature basis,
\begin{equation} \label{eq:beta-def}
   \beta = \frac{\sum_i q_i\, L_i}{\sum_i q_i^2} .
\end{equation}
According to \cref{eq:alpha-ref}, $\beta$ is the coefficient of $y^2$ and thus the same curvature as in \cref{eq:curvature}. Since $q$ is orthogonal to $y$, an error in the curvature does not propagate into the spectral index to first order, which largely decorrelates the uncertainties of $\alpha$ and $\beta$.

Finally, the deviation term is a Wiener process $\tilde{\delta}$ in frequency, from which the components along both basis functions are removed,
\begin{equation} \label{eq:delta-projection}
   \delta_i = \tilde{\delta}_i - \frac{\sum_j \tilde{\delta}_j\, y_j}{\sum_j y_j^2}\, y_i - \frac{\sum_j \tilde{\delta}_j\, q_j}{\sum_j q_j^2}\, q_i ,
\end{equation}
such that $\sum_i \delta_i\, y_i = \sum_i \delta_i\, q_i = 0$. Since this projection is linear, it does not matter whether it is applied before or after the spatial correlation of $\tilde{\delta}$, and the orthogonality holds in every pixel. Given $\alpha$ and $\beta$, the deviation term is the residual spectrum,
\begin{equation} \label{eq:delta-def}
   \delta_i = L_i - \alpha\, y_i - \beta\, q_i ,
\end{equation}
which carries neither slope nor curvature and vanishes at the reference frequency.

\section{Kernel split} \label{app:kernel-split}

In this appendix, we visualize the PSF kernel split and quantify the corresponding approximation errors and achievable memory savings. As introduced in \cref{sec:kernel-split}, we split the PSF convolution at the core of the \texttt{fast-resolve} response into a full-resolution convolution with the central part of the kernel and a downsampled convolution with its outer parts, in order to reduce the memory footprint for high-resolution multi-frequency imaging. The split only applies to the kernel of the response function $I^\text{PSF}$, while the convolution with the inverse noise covariance kernel $K^{-1}$ can be applied without any padding of the input.

Formally, we decompose the PSF kernel into a central and an outer part,
\begin{equation} \label{eq:kernel-split}
   I^\text{PSF} = M_\text{c}\, I^\text{PSF} + (1 - M_\text{c})\, I^\text{PSF} \equiv I^\text{PSF}_\text{c} + I^\text{PSF}_\text{o},
\end{equation}
where $M_\text{c}$ is a mask that selects the central $(n_\text{c}, n_\text{c})$ pixels of the kernel. Since the convolution is linear, the split itself is exact,
\begin{equation} \label{eq:split-conv}
   I^\text{PSF} \ast I = I^\text{PSF}_\text{c} \ast I + I^\text{PSF}_\text{o} \ast I
   \approx I^\text{PSF}_\text{c} \ast I + z^2\, U\big[(D\, I^\text{PSF}_\text{o}) \ast (D\, I)\big],
\end{equation}
where $D$ averages blocks of $z \times z$ pixels, $U$ upsamples the result back to the full grid by repeating each pixel $z \times z$ times, and the factor $z^2$ accounts for the larger pixel area at the reduced resolution. Because $I^\text{PSF}_\text{c}$ has compact support, the first term only requires padding the sky to $(n+n_\text{c}, n+n_\text{c})$, similar to the overlap-add method. The second term retains the full extent of the kernel but is evaluated on a grid that is coarser by a factor $z$ in each dimension. The only approximation therefore lies in the downsampling of the outer kernel part and the sky in the second term, which is accurate as long as $I^\text{PSF}_\text{o}$ varies on scales much larger than $z$ pixels. Related decompositions of a PSF convolution into several convolutions with limited support are used for spatially variant PSFs, for example in the patched convolution of \citet{eberle2026b}.

\begin{figure}[t]
  \resizebox{\hsize}{!}{\includegraphics{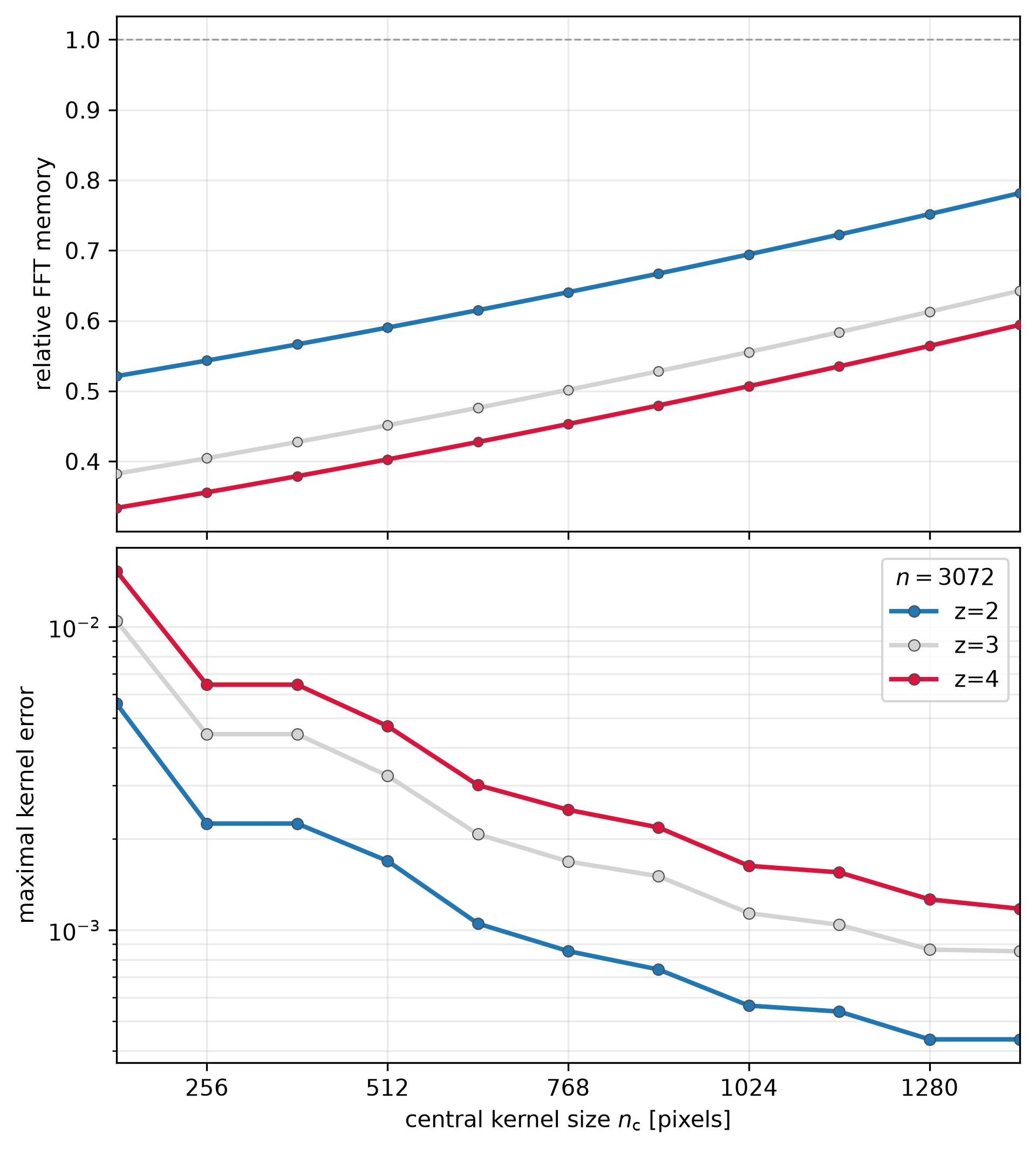}}
  \caption{\textit{Upper panel:} relative memory footprint of the two-step convolution compared to the full-resolution convolution for an image resolution of $n = 3072$ pixels per dimension. \textit{Lower panel:} maximum error of the downsampled kernel compared to the full-resolution kernel. Both quantities are shown as a function of the central kernel size $n_\text{c}$ for several downsampling factors $z$.}
  \label{fig:split-comparison}
\end{figure}

For a sky model of shape $(n, n)$, we save memory by splitting the single large PSF convolution of shape $(2n, 2n)$ into two smaller ones of shapes $(n+n_\text{c}, n+n_\text{c})$ and $(2n/z, 2n/z)$, where $n_\text{c}$ is the size of the central kernel and $z$ the downsampling factor. The upper panel in \cref{fig:split-comparison} visualizes the relative memory consumption of the split convolution compared to the single one for several values of $z$ and $n_\text{c}$ for our sky resolution of $n = 3072$.  Smaller central kernels and larger downsampling factors reduce the memory footprint, but $n_\text{c}$ must remain large enough to contain the full peak of the PSF kernel for the approximation to stay valid. Depending on the chosen central kernel size and the downsampling factor, we can save up to two thirds of the memory compared to the single, large convolution. For our configuration with $n_\text{c} = 768$ and $z = 2$, the split saves about a third.

The choice of $n_\text{c}$ and $z$ depends on the required accuracy of the approximation. The lower panel in \cref{fig:split-comparison} shows the maximal error of the downsampled PSF kernel compared to the full-resolution kernel outside of the central kernel region. For our sky model with $n = 3072$, a central kernel size of $768$ seems to be a good trade-off between memory consumption and approximation errors. Since we upsampled our initial sky model by a factor of $2$ during the zoom transition, we also chose a downsampling factor of $z = 2$ for the split PSF convolution. With this configuration, we were able to run the inference on an NVIDIA H100 NVL GPU with 94\,GB of memory.

\begin{figure*}
\centering
   \includegraphics[width=17cm]{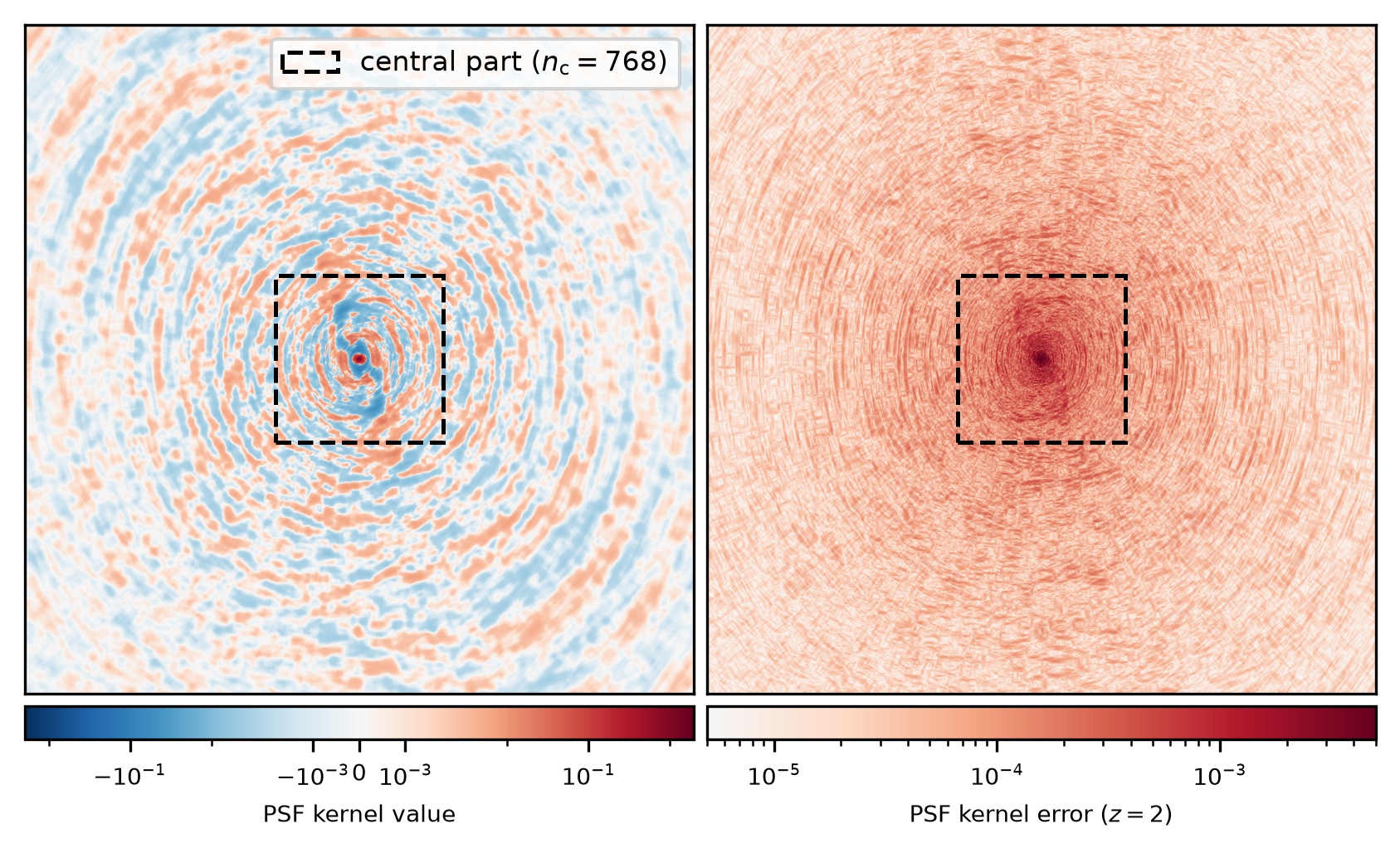}
   \caption{\textit{Left panel:} PSF kernel for the MeerKAT ESO137-006 observation at the reference frequency of 1030\,MHz. \textit{Right panel:} absolute error of the downsampled PSF kernel relative to the original one for a downsampling factor of $z = 2$. Both panels show an $(n, n)$-shaped cutout of the inner half of the $(2n, 2n)$-shaped PSF kernel. Additionally, the central part ($n_\text{c} = 768$) of the kernel is marked, which is kept at the full resolution during the reconstruction.}
   \label{fig:split-kernel}
\end{figure*}

To give further insight into the shape of the PSF kernel, the left panel in \cref{fig:split-kernel} depicts the PSF kernel for the MeerKAT ESO137-006 observation at the reference frequency, which peaks at the kernel center but still has non-zero values at the edges. We note that the plot only shows an $(n, n)$-shaped cutout of the inner half of the $(2n, 2n)$-shaped PSF kernel. Additionally, we mark the central part ($n_\text{c} = 768$) of the kernel, which we keep at the full resolution for our reconstruction while we downsample the outer part of the kernel.

The right panel in \cref{fig:split-kernel} shows the absolute error of the downsampled ($z = 2$) PSF kernel relative to the original one. One can see that the errors are highest in the central part of the kernel, where the kernel has the maximal values. Since we keep the central part at full resolution, we avoid these large errors and keep only the ones outside of the central region, which are acceptable. For $n_\text{c} = 768$ and $z = 2$, the maximal error outside the central part is $4 \times 10^{-4}$ of the kernel peak, and the median error only $6 \times 10^{-6}$. Overall, the kernel split allows us to save a considerable amount of memory in the PSF convolution, which becomes especially important for multi-frequency imaging, as the convolution has to be performed separately for each model frequency. 

\section{Visibility weights} \label{app:weights}

The visibility weights of the calibrated data were constant within each channel and did not reflect the noise level of the visibilities. Since the noise changes across the band, such weights would misweight the channels relative to each other and bias the spectral index and curvature. We thus measured the noise of each channel $c$ from second differences of neighboring channels,
\begin{equation} \label{eq:second-diff}
   e_c = h_2\, V_{c-1} - (h_1 + h_2)\, V_c + h_1\, V_{c+1},
\end{equation}
where $h_1$ and $h_2$ are the frequency spacings to the lower and upper neighbor. These differences cancel the sky signal up to its linear change in frequency. The median ratio of $|e_c|^2$ to the variance predicted by the weights $w$ gives a correction factor $f_c$, and the new weights are $w/f_c$.

The measured noise is about three times lower than the weights suggest in the LO band and almost four times lower in the HI band. Since the factors do not rise toward short baselines, no sky signal enters the estimate, and with the corrected weights, the residuals on long baselines are close to the noise level. In addition, the reconstruction infers a factor of the noise variance for each model frequency and Fourier mode, with an inverse-gamma prior of mode 1 and mean 1.05. These factors stay at their prior value on long baselines and rise to about 1.1--1.5 only on the shortest baselines below 1\,k$\lambda$.

\section{Synthetic data test} \label{app:synthetic}

\begin{figure*}[p]
\centering
   \includegraphics[width=16.5cm]{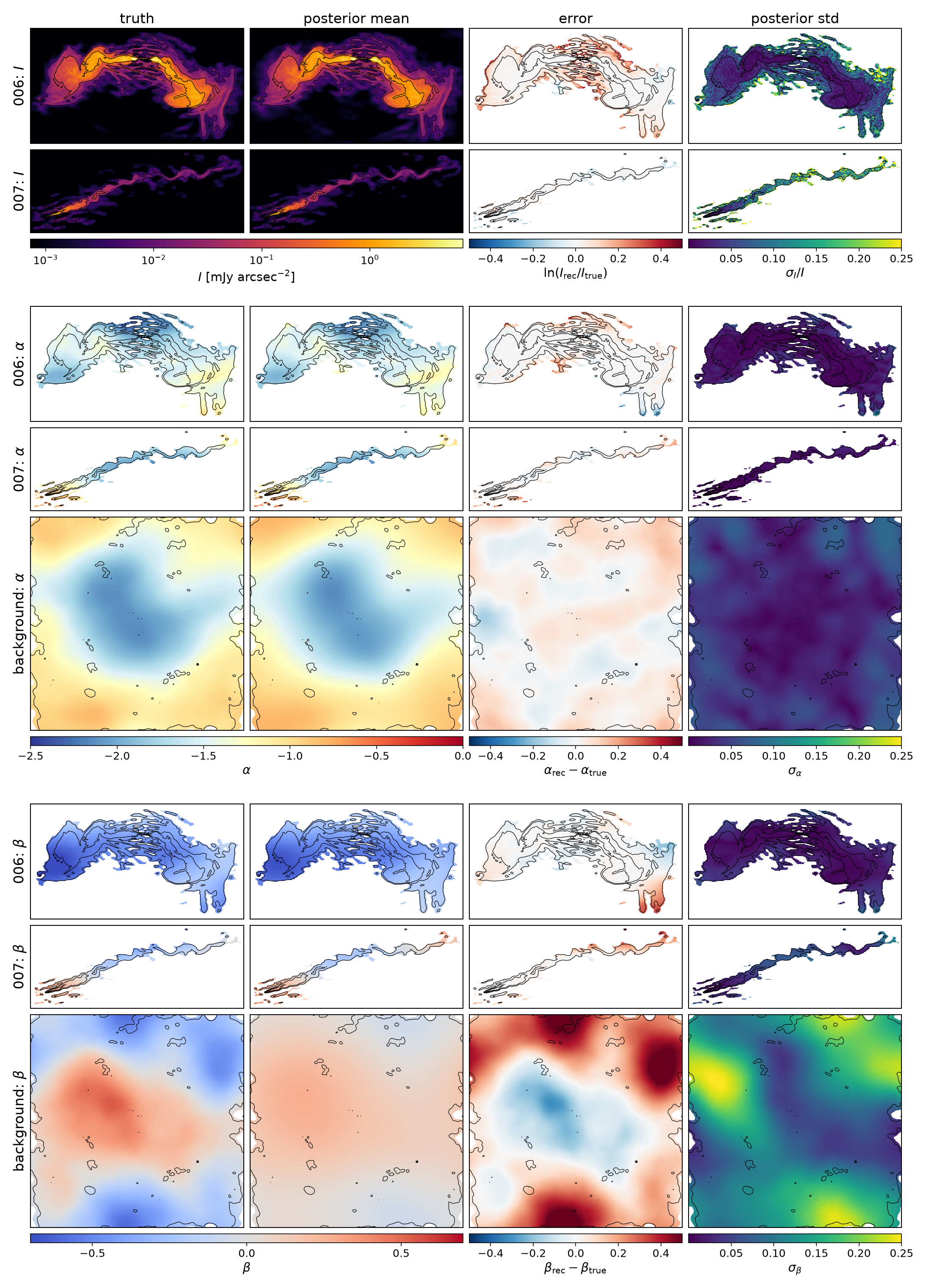}
   \caption{Ground truth, posterior mean, error, and posterior standard deviation, from left to right, in the synthetic test. The top rows show the sky brightness of ESO137-006 and ESO137-007, labeled 006 and 007, and the middle and bottom rows the spectral index and curvature of both galaxies and the background. Contours show the true sky brightness at $10^{-3}$, $10^{-2}$, and $10^{-1}$ of the peak of each component.}
   \label{fig:synthetic-maps}
\end{figure*}

This appendix gives further results of the synthetic data test of \cref{sec:synthetic}. \Cref{tab:synthetic-metrics} lists the accuracy of the recovered flux, spectral index, and spectral curvature for all model components. For each component, it gives the number of pixels or sources, the ratio of the recovered and true flux, the brightness-weighted bias and rms error of the spectral index and curvature, and the fraction of pixels or sources whose error lies within the $1\sigma$ interval, which is 68\% for calibrated uncertainties. For the background, all pixels are included, whereas for ESO137-006 and ESO137-007, two ranges of the brightness relative to their peak are distinguished. \Cref{fig:synthetic-maps} compares the ground truth and the reconstruction of the two galaxies and, for the spectral parameters, the background.

Both galaxies are recovered accurately in their bright parts, above $10^{-2}$ of their peak brightness. There, the flux is recovered within 0.2\%, and the spectral index and curvature are recovered with rms errors below 0.02 and negligible biases. Within the inner contours, the error maps are close to zero, and the posterior mean reproduces the structure of the true spectral index and curvature maps. Toward the faint edges, where the background contributes a significant part of the emission, the errors grow to about 0.05 for $\alpha$ and 0.08--0.09 for $\beta$. The brightness of ESO137-006 is slightly overestimated there, and the largest curvature errors lie in the faint extensions at the lower right of ESO137-006 and at the faint end of the tail of ESO137-007, where the curvature is overestimated.

The posterior standard deviation of the spectral index is small across both galaxies and underestimates the error by a factor of about 1.5 for ESO137-006 and 3.5 for ESO137-007. Accordingly, only about half of the pixels of ESO137-006 and a fifth of those of ESO137-007 lie within the $1\sigma$ interval. For the spectral curvature, the uncertainties are better calibrated.

The spectral index of the background is recovered well. Its posterior mean reproduces the large-scale structure of the truth, with a steep spectrum in the center and flatter spectra toward the edges, and the remaining errors amount to a bias of $+0.03$ and an rms of 0.06. Its spectral curvature, in contrast, is not constrained by the data. The posterior mean is nearly constant and slightly positive, such that the error map mirrors the true curvature, with an rms error of 0.22. The posterior standard deviation is correspondingly large, but only 40\% of the pixels lie within the $1\sigma$ interval.

For the compact sources, the flux is recovered within about 1\% for the point sources and small extended sources, and within about 6\% for the large extended sources. Their spectral index is recovered without significant bias and with rms errors of 0.1--0.2, whereas the larger rms errors of the curvature of 0.22--0.26 reflect that it largely follows the prior. For both spectral parameters, 85--100\% of the sources lie within the $1\sigma$ interval, so their uncertainties are conservative.

In summary, the synthetic test shows that the reconstruction recovers the sky brightness, spectral index, and spectral curvature of the two galaxies reliably, apart from their faintest edges. For the compact sources, the sky brightness and spectral index are recovered reliably as well, whereas their spectral curvature largely follows the prior.

\begin{table}[h]
\caption{Accuracy of the synthetic reconstruction.}
\label{tab:synthetic-metrics}
\centering\footnotesize\setlength{\tabcolsep}{4pt}\renewcommand{\arraystretch}{1.2}
\resizebox{\hsize}{!}{%
\begin{tabular}{llrrrrrrrr}
\hline\hline
\noalign{\vskip 4pt}
Component & Range & $N$ & $F_\mathrm{rec}/F_\mathrm{true}$ & $\Delta\alpha$ & rms$_\alpha$ & $<1\sigma_\alpha$ & $\Delta\beta$ & rms$_\beta$ & $<1\sigma_\beta$ \\
\noalign{\vskip 4pt}
\hline
\noalign{\vskip 4pt}
ESO137-006 & $>10^{-2}$ & 4645 & 1.002 & $0.000$ & 0.007 & 57\% & $+0.001$ & 0.013 & 59\% \\
 & $10^{-3}$--$10^{-2}$ & 5910 & 1.040 & $+0.007$ & 0.049 & 47\% & $+0.010$ & 0.078 & 34\% \\
ESO137-007 & $>10^{-2}$ & 702 & 1.000 & $0.000$ & 0.016 & 18\% & $-0.003$ & 0.011 & 94\% \\
 & $10^{-3}$--$10^{-2}$ & 2846 & 0.998 & $+0.011$ & 0.043 & 21\% & $+0.043$ & 0.094 & 60\% \\
Background & all & 2359296 & 0.978 & $+0.026$ & 0.056 & 48\% & $+0.096$ & 0.223 & 40\% \\
Point sources & per source & 44 & 1.002 & $-0.007$ & 0.097 & 98\% & $-0.043$ & 0.221 & 89\% \\
Small ext. sources & per source & 131 & 1.012 & $+0.030$ & 0.202 & 95\% & $+0.025$ & 0.241 & 85\% \\
Large ext. sources & per source & 11 & 0.944 & $+0.046$ & 0.130 & 91\% & $+0.071$ & 0.256 & 100\% \\
\noalign{\vskip 4pt}
\hline
\end{tabular}
}
\end{table}

\section{Prior parameters for the M\&M model} \label{app:params}

The different components of the M\&M prior model possess different hyper-parameters that need to be set to initialize the models. The extended sources and the background component are both described by the GP model, for which we specify several hyper-parameters of the field and its correlation structure. These are the same for all diffuse components and are listed in \cref{tab:params}. Only the mean offset of the sky brightness differs between the components. For the extended sources, it follows the local mean flux in the previous \texttt{aim-resolve} iteration, and for the background, the mean flux outside the detected components (for more details, see \citealt{fuchs2026}). For the deviation term, we use a Wiener process with a sigma of $(0.2, 0.08)$, where the first entry corresponds to the mean and the second one to the standard deviation. The exact definitions of the GP model parameters are given in \citet{arras2022}. The prior mean of the spectral index of $-1$ with a standard deviation of $0.5$ covers the typical range of synchrotron spectra. The prior of the spectral curvature has zero mean and favors neither a steepening nor a flattening spectrum.

The spectral index and the spectral curvature share one power spectrum, whose shape parameters are given in the spectral index columns. For the point sources, we specify the mean and the standard deviation of the log sky brightness, the spectral index, and the spectral curvature, as well as the underlying process of the deviation term. Whereas the priors for the spectral index and curvature are the same for all point sources, with the same values as in \cref{tab:params}, the mean of the log sky brightness is set to the logarithm of the total flux within the source in the previous \texttt{aim-resolve} iteration, with a standard deviation of $1$ on a logarithmic scale. The Wiener process uses the same sigma as above.

\begin{table}[h]
\caption{Hyper-parameter priors for the multi-frequency model.}
\label{tab:params}
\centering
\footnotesize\setlength{\tabcolsep}{3pt}
\begin{tabular}{l cc cc cc}
\hline\hline
\noalign{\vskip 4pt}
Model & \multicolumn{2}{c}{Sky brightness} & \multicolumn{2}{c}{Spectral index} & \multicolumn{2}{c}{Spectral curvature} \\
& mean & std & mean & std & mean & std \\
\noalign{\vskip 4pt}
\hline
\noalign{\vskip 4pt}
   mean & & & $-1$ & 0.5 & 0 & 0.3 \\
   zero mode &  0.3 & 0.3 &  & & & \\
   fluctuations & 1 & 0.5 &  0.7 & 0.3 & 0.3 & 0.15 \\
   loglogavgslope & $-1.4$ & 0.4 & $-2.5$ & 0.5 & \multicolumn{2}{c}{shared} \\
   flexibility & 0.2 & 0.2 &  0.2 & 0.2 & \multicolumn{2}{c}{shared} \\
   asperity & 0.05 & 0.05 &  0.05 & 0.05 & \multicolumn{2}{c}{shared} \\
\noalign{\vskip 4pt}
\hline
\end{tabular}
\end{table}

\section{Additional figures} \label{app:additional-figures}

This appendix collects further figures that were left out of the main text to keep it focused. They show the posterior uncertainties of ESO137-006 and ESO137-007 and the multi-frequency reconstructions of the brightest small extended sources in the FOV.

\subsection{Reconstruction uncertainties} \label{app:uncertainties}

\begin{figure}[h]
  \resizebox{\hsize}{!}{\includegraphics{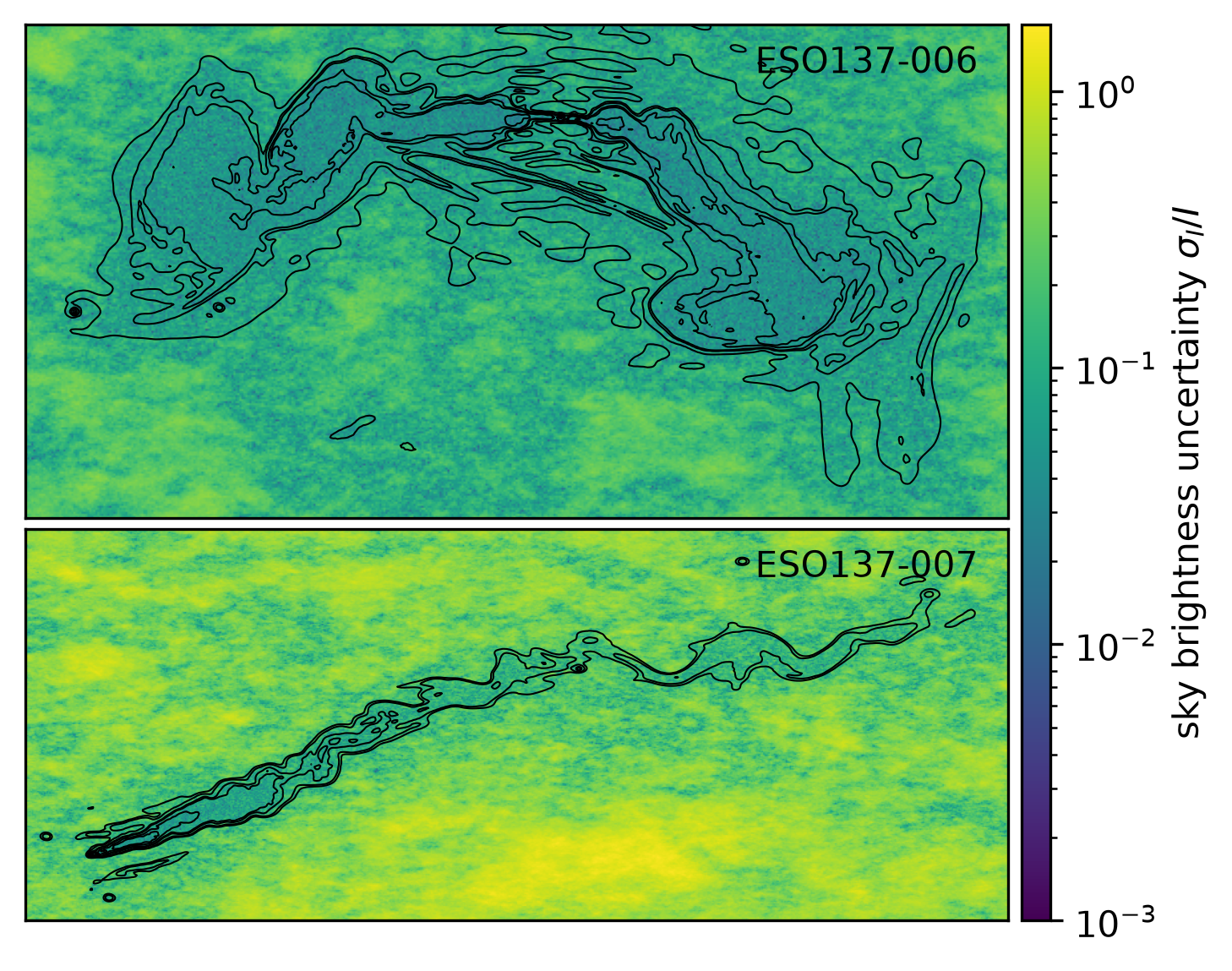}}
  \caption{Relative posterior standard deviation of the sky brightness of ESO137-006 and ESO137-007 at the reference frequency of 1030\,MHz. It is lowest in the bright parts of the galaxies, at about 1--4\%, and grows toward their fainter parts.}
  \label{fig:cs-1054mhz-std}
\end{figure}

\begin{figure}[h]
  \resizebox{\hsize}{!}{\includegraphics{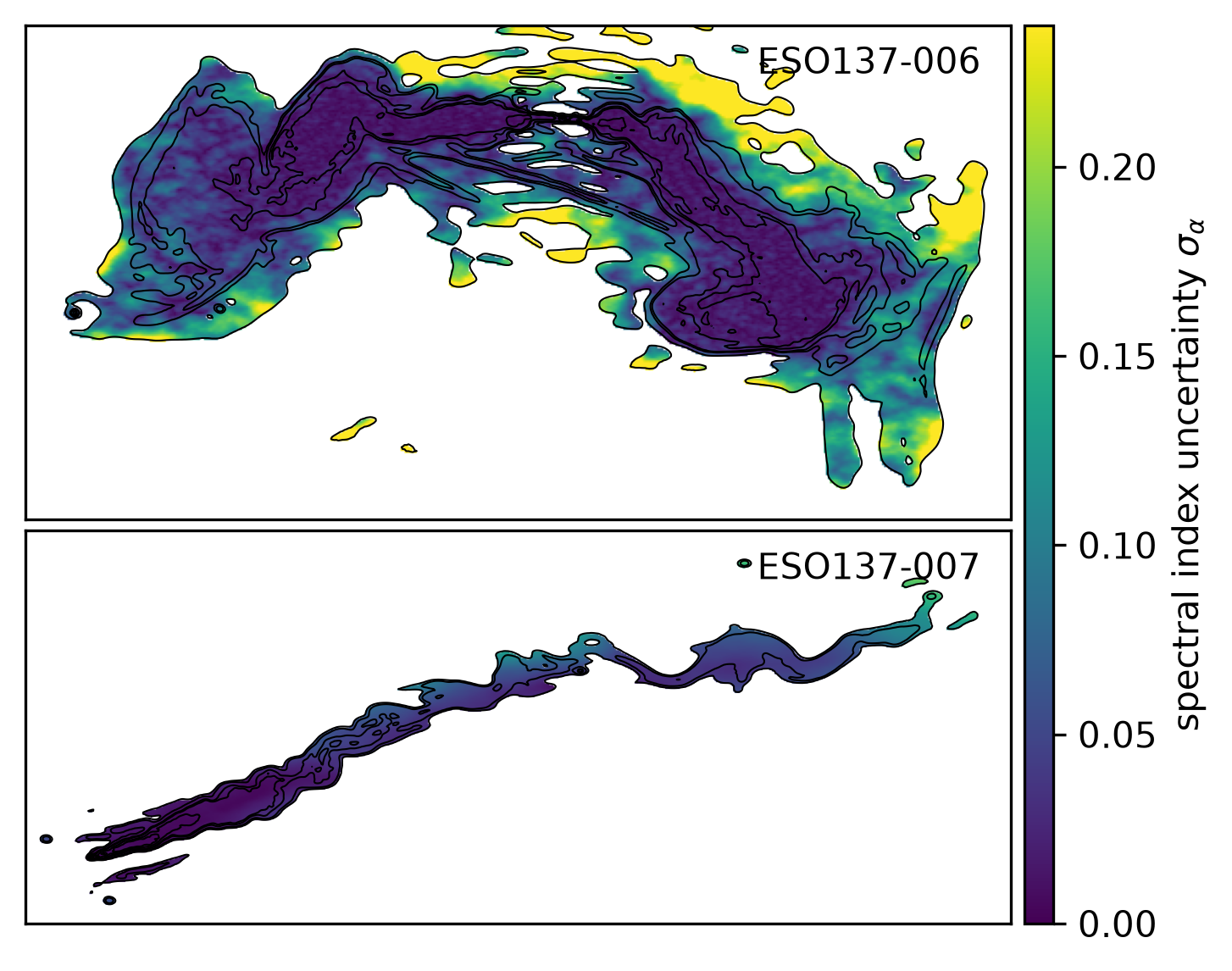}}
  \caption{Posterior standard deviation of the spectral index of ESO137-006 and ESO137-007. It is small for ESO137-007 and the bright parts of ESO137-006. For the latter, it increases toward the fainter parts of the galaxy and is highest at some edges and filamentary structures. As the synthetic test in \cref{sec:synthetic} showed, these values underestimate the actual errors.}
  \label{fig:cs-alpha-std}
\end{figure}

\begin{figure}[h]
  \resizebox{\hsize}{!}{\includegraphics{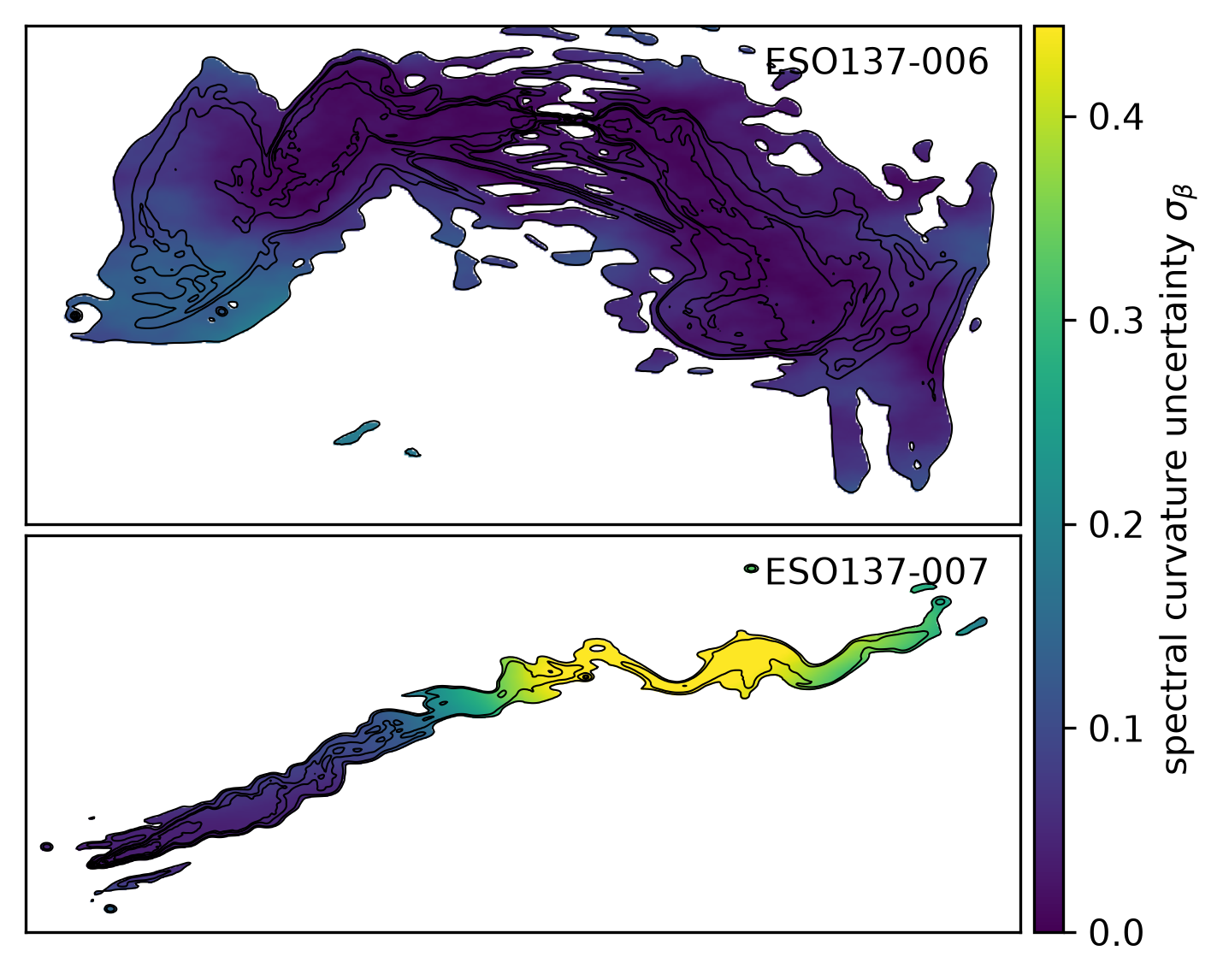}}
  \caption{Posterior standard deviation of the spectral curvature of ESO137-006 and ESO137-007. For most parts of ESO137-006, it is about $0.01$--$0.05$ and rises to $0.1$--$0.2$ toward its fainter edges, most strongly in the left lobe. Along the tail of ESO137-007, it grows to about $0.4$--$0.5$ in its faint middle and outer parts.}
  \label{fig:cs-curvature-std}
\end{figure}

The pixel-wise uncertainties of the two galaxies, derived from the posterior samples of our reconstruction, are shown in \cref{fig:cs-1054mhz-std} for the sky brightness at the reference frequency, in \cref{fig:cs-alpha-std} for the spectral index, and in \cref{fig:cs-curvature-std} for the spectral curvature. In all cases, the uncertainty is smallest in the bright regions of the galaxies and grows toward their fainter parts, while its absolute values are underestimated, as shown in \cref{sec:synthetic}.

\subsection{Small extended sources} \label{app:tiles}

\begin{figure*}
\centering
   \includegraphics[width=17cm]{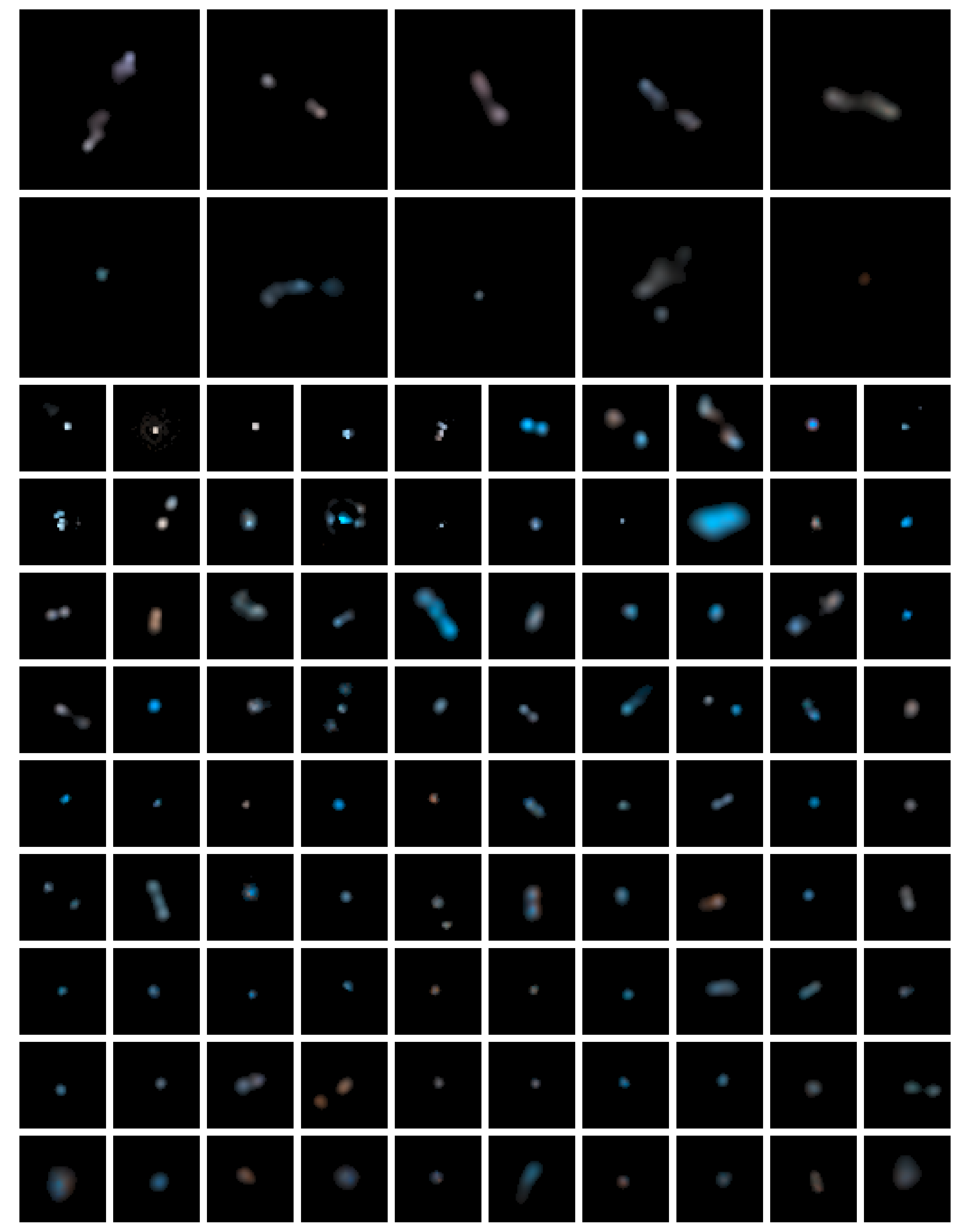}
   \caption{Multi-frequency reconstructions of the brightest small extended sources in the FOV. The images are cutouts of the central 75\% of the corresponding model components. As in \cref{fig:sky-rgb}, the brightness of each pixel represents the total flux on a logarithmic scale, and the color indicates the spectral shape, ranging from blue for flatter to red for steeper spectra. The remaining, fainter sources are not included in this plot, as they are hardly visible at the same brightness scale.}
   \label{fig:tiles-rgb}
\end{figure*}

\begin{figure*}
\centering
   \includegraphics[width=17cm]{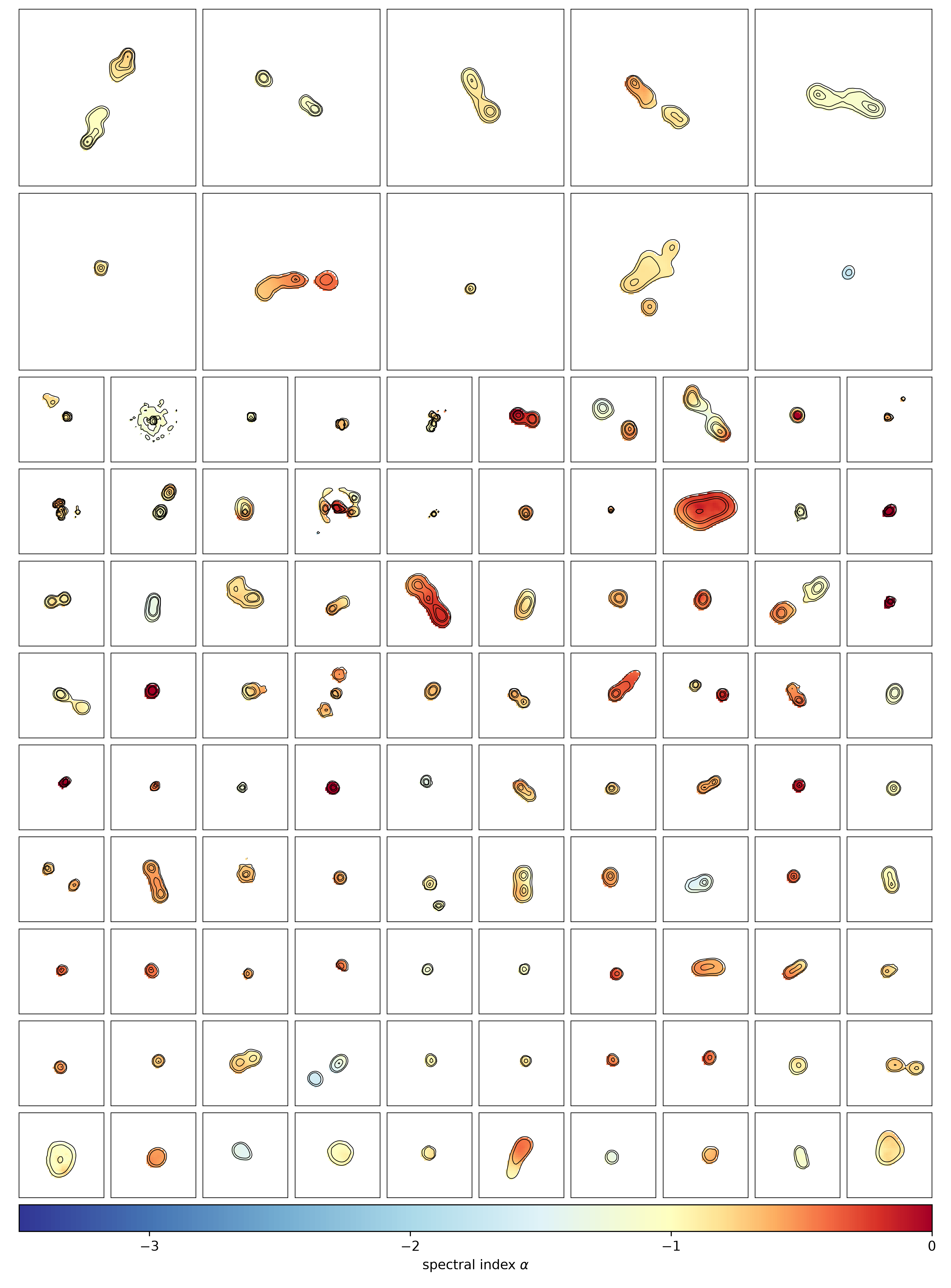}
   \caption{Spectral index maps of the brightest small extended sources shown in \cref{fig:tiles-rgb}. As in \cref{fig:tiles-rgb}, the images are cutouts of the corresponding model components. The individual sources feature different spectral behaviors.}
   \label{fig:tiles-alpha}
\end{figure*}

\begin{figure*}
\centering
   \includegraphics[width=17cm]{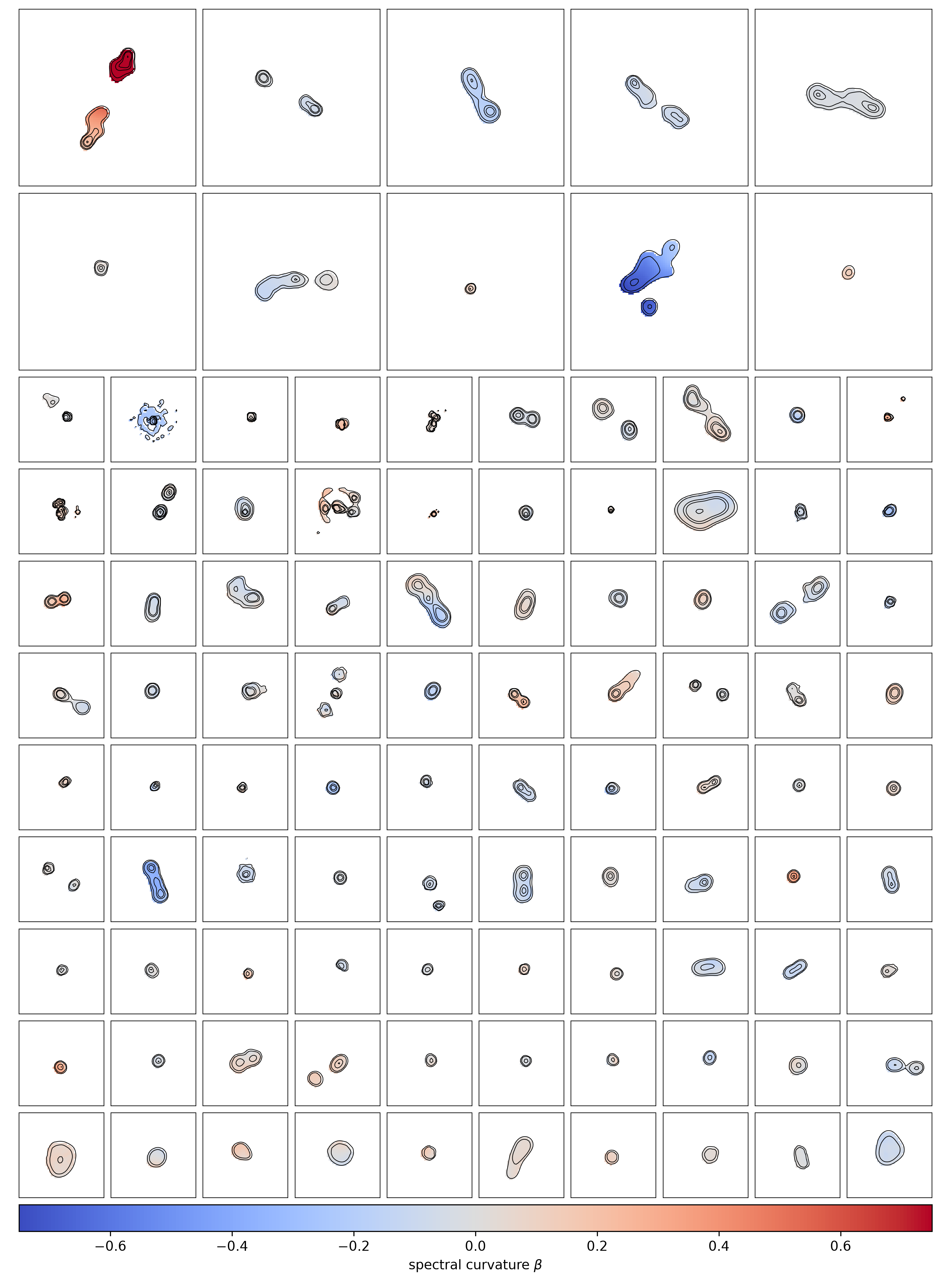}
   \caption{Spectral curvature maps of the brightest small extended sources shown in \cref{fig:tiles-rgb}. As in \cref{fig:tiles-rgb}, the images are cutouts of the corresponding model components. As shown by our synthetic test, the curvature of these compact sources largely follows the prior and is not interpreted.}
   \label{fig:tiles-curvature}
\end{figure*}

Besides the two prominent radio galaxies, our M\&M model contains many small extended components, which describe the remaining resolved sources in the FOV. \Cref{fig:tiles-rgb} provides a zoomed view of the brightest of these sources, and \cref{fig:tiles-alpha} and \cref{fig:tiles-curvature} show the corresponding spectral index and spectral curvature maps. The sources exhibit a variety of spectral behaviors. Their spectral curvature, however, is hardly constrained by the data and largely follows the prior (\cref{sec:synthetic}), so we do not interpret it.

\end{appendix}

\end{document}